\documentclass[universe,article,accept,pdftex,moreauthors]{Definitions/mdpi}

\usepackage{aas_macros}
\firstpage{1} 
\pubvolume{1}
\issuenum{1}
\articlenumber{0}
\pubyear{2026}
\copyrightyear{2026}
\datereceived{ } 
\daterevised{ } 
\dateaccepted{ } 
\datepublished{ } 

\Title{The applicability of the averaged transition probability of neutrino oscillation in astrophysics}

\Author{Paul C.~W.~Lai $^{1, 2}$*\orcidA{}}

\AuthorNames{Paul C.~W.~Lai}

\address{%
$^{1}$ \quad Mullard Space Science Laboratory, University College London, Holmbury St. Mary, Surrey RH5 6NT, United Kingdom\\
$^{2}$ \quad Institute for Theoretical Particle Physics and Cosmology, RWTH Aachen University, Sommerfeldstraße 16, D-52074 Aachen, Germany}

\corres{Correspondence: chong.wa.lai@rwth-aachen.de}

\abstract{
High-energy astrophysical neutrinos are predominantly produced through 
charged-pion decay, yielding a flavour ratio of $f_e:f_\mu:f_\tau=1/3:2/3:0$ 
at the source. 
During propagation, neutrino oscillations modify this composition, 
and the flavour ratio measured at Earth is commonly expected to correspond 
to the oscillation-averaged value. 
Deviations from this standard picture are typically interpreted as signatures 
of new physics in the neutrino sector or alternative production mechanisms at the source. 
However, before invoking physics beyond the standard picture, it is essential 
to establish the validity of the conventional prediction itself. 
In this work, we review and quantify the conditions under which the 
oscillation-averaged transition probability is applicable, thereby laying 
the groundwork for future studies of astrophysical neutrino flavour ratios.}


\begin{document}


\section{Introduction}
Neutrinos come in three flavours---the electron, muon, and tau neutrinos ($\nu_e, \nu_\mu, \nu_\tau$).
When neutrinos travel in vacuum or some medium, the composition of their flavours changes, a phenomenon known as neutrino oscillation. 
By measuring the neutrino flavour composition
    of a certain source at a certain distance,
    we can study the neutrino oscillation
    properties, such as the mixing angles \citep{Esteban2024JHEP}, and/or the
    neutrino production mechanisms of the emitting sources
    \citep[e.g.,][]{IceCube2026PRL_flavour}.
For example, for terrestrial neutrino 
    production sites, such as accelerators and nuclear 
    reactors, we have excellent understanding of the neutrino production mechanism and also a precise measurement of the distance between the source and the detector, such that 
    we can measure the oscillation properties with great precision
    \citep[e.g.,][]{DayaBay2023PRL, SNO2025PRL, T2K2025}.
Another example is the solar neutrinos, which enable us to derive the neutrino properties and also to verify our understandings of neutrino production processes happening inside the Sun
    \citep[e.g.,][]{Borexino2019PRD, Borexino2020PRD, SNO2024PRD, SuperK2024PRD}.

Thanks to current neutrino observatories such as IceCube \citep{IceCube18Sci, IceCube22Sci, IceCube23Sci} and Super-Kamiokande \citep{SuperK2021PRD},
    and also future observatories
    such as IceCube-Gen2 \citep{IceCube-Gen22021JPhG},
    KM3NeT \citep{KM3NeT2024EPJC},
    Baikal-GVD \citep{Baikal19arxiv},
    P-ONE \citep{Agostini20NatAst},
    HUNT \citep{HUNT2024icrc}, 
    TRIDENT \citep{TRIDENT2023NatAs},
    NEON \citep{NEON2024arXiv}, 
    and Hyper-Kamiokande \citep{HyperK2018arXiv},
    the applications of astrophysical neutrinos are receiving more attention from astrophysicists and particle physicists.
Studies of astrophysical neutrino flavour
    ratio can be mainly divided into two
    directions: 
    1) to study the fundamental properties of neutrinos, and 
    2) to study the physical processes happening in the astrophysical environments.
Despite many downsides to study
    astrophysical neutrinos
    such as poor distance measurements and
    uncertain neutrino production mechanisms, 
    the large distance between 
    the source and the detector provides a
    unique opportunity to probe the oscillation or propagation properties
    in a different regime, and test frontier theoretical models which effects only become detectable when the neutrino travels for a long distance,
    such as Lorentz invariance violation and quantum gravity \citep{IceCube2022NatPh, Bustamante2025PRD}.
On the other hand, if we assume that the neutrino
    oscillation property does not alter 
    for large distance propagation in the astrophysical environment, the measured neutrino flavour ratio can help verify the neutrino production mechanisms at the source.

For high-energy astrophysical neutrinos
    ($\gtrsim$GeV), the consensus is
    that they are predominantly produced in 
    pion decays \citep[e.g.,][]{Oikonomou2019MNRAS, Fang2022ApJ, 
    Rodrigues2026NewAR, Winter2026PhRvD}.
Pions are produced when high-energy
    cosmic rays collide with a photon
    or a nucleus.
A negatively charged pion
    will shortly decay
    into a muon and a muon antineutrino.
The muon will then decay into 
    an electron, an electron antineutrino,
    and a muon neutrino, i.e.~
\begin{align}
    \pi^- &\rightarrow \mu^- + \bar{\nu}_\mu \rightarrow e^- + \bar{\nu}_e + \nu_\mu + \bar{\nu}_\mu \ .
\end{align}
The final products
    contain one electron neutrino and two muon neutrinos and are the same for positively charged pions (counting both neutrinos and antineutrinos).
Given the neutrino flavour ratio at production is 
    $f_e:f_\mu:f_\tau=1/3:2/3:0$, 
    the predicted flavour ratio measured at Earth
    is very close to equipartition,
    which corresponds to the oscillation-averaged value
    (see Section~\ref{sec:stand_osc}).
Indeed, current measurements of the ratio of the astrophysical neutrino background are consistent with the equipartition expectation \citep{IceCube2026PRL_flavour}.
However, specific scenarios could lead to a flavour ratio different from the equipartition, which require observations of better sensitivity to test these models.
From the production perspective,
    muon-damping and neutron decays could result in a production flavour ratio different from $f_e:f_\mu:f_\tau=1/3:2/3:0$ and thus a different flavour ratio at the detection sites \citep{Hummer10Astroparticle, Baerwald2011PRD, Riabtsev2023PLB, Coleman2024PRD}.
From the oscillation perspective, 
    theoretical models such as physics beyond the standard model or 
    Lorentz violation could change the oscillation properties and thus predict 
    a different measured flavour ratio \citep{Arguelles2015PRL, Bustamante2017PRD, Rasmussen2017PRD}.
In order to test the non-conventional theories,
    it is essential to establish a solid foundation for the conventional model, such that when more precise measurements become available, 
    the result can be correctly interpreted.

In this article, we revisit the reasons behind the conventional equal-ratio flavour prediction and quantify the 
necessary conditions that lead to this result.
Most of the media through which astrophysical neutrinos propagate, such as the interstellar medium, the circumgalactic medium, and the intergalactic medium, typically have very low number densities ($n_{\rm H}\lesssim 1\,\mathrm{cm}^{-3}$), such that matter effects can be neglected.
However, astrophysical neutrinos may encounter much denser environments either shortly after their production or during propagation, where matter effects may become significant. Examples include the interiors of stars and the Earth.
In this work, we restrict our consideration to neutrino propagation in vacuum-like media, while the effects of matter are left for future studies.
Unless specified, all the neutrino oscillation calculations are performed using the following parameter values taken from Ref.~\cite{Esteban2024JHEP}:
$\Delta m^2_{21} = 7.49\times10^{-5}\,{\rm eV}^2$,
$\Delta m^2_{31} = 2.513\times10^{-3}\,{\rm eV}^2$,
$\theta_{12}=33.68^\circ$,
$\theta_{23}=43.3^\circ$,
$\theta_{13}=8.56^\circ$, and
$\delta_{\rm CP}=212^\circ$, in which
the normal mass ordering (NO) is assumed.
We adopt the Planck units where $c=\hbar=1$.

\section{Standard neutrino oscillation formula and flavour equipartition} \label{sec:stand_osc}
The classical neutrino oscillation formula is 
    given by
\begin{align} \label{eq:neu_osc_prob2}
    P_{\alpha\beta}^{\rm std} (L, E)=
    \Re{\left[ \sum_{j,k} 
    U^*_{\alpha j} U_{\beta j} U_{\alpha k} U^*_{\beta k}
    \exp \left( -i \frac{\Delta m^2_{jk} L}{2E} \right) \right]} 
\end{align}
or, more explicitly
\begin{align} \label{eq:neu_osc_prob}
    P_{\alpha\beta}^{\rm std} (L, E)=
    \delta_{\alpha\beta} & - 
    4 \sum_{j>k} 
    \Re(U^*_{\alpha j} U_{\beta j} U_{\alpha k} U^*_{\beta k})
    \sin^2 \left( \frac{\Delta m^2_{jk} L}{4E} \right) 
    \nonumber
    \\ 
    & + 2 \sum_{j>k} 
    \Im(U^*_{\alpha j} U_{\beta j} U_{\alpha k} U^*_{\beta k})
    \sin \left( \frac{\Delta m^2_{jk} L}{2E} \right) \ 
\end{align}
\citep{Barger13Book}, where
    $\alpha, \beta = e,\mu,$ or $\tau$,
    $j,k =1,2,$ or $3$,
    $P_{\alpha\beta}$ is the probability of detecting neutrino with flavour $\beta$ 
    given the original neutrino flavour 
    $\alpha$,
    $U_{\alpha i}$ is the Pontecorvo-Maki-Nakagawa-Sakata matrix (PMNS matrix) \citep{Esteban2024JHEP},
    $\Delta m^2_{jk} = m^2_j-m^2_k$,
    $m_j$ is the mass of the neutrino mass eigenstate $j$,
    $L$ is the distance travelled by the neutrino,
    and $E$ is the energy of the neutrino.
The oscillation length is therefore given by
    $L_{jk}^{\rm osc} = (4\pi E)/\Delta m^2_{jk}$.
Eq.~\ref{eq:neu_osc_prob} consists of 
    periodic functions only,
    such that we can define 
    the \textit{averaged transition probability} $P_{\alpha\beta}^{\rm ave}$ by
    taking the average of all the oscillating functions,
    i.e.~$\langle \sin x\rangle=0$ and
    $\langle \sin^2 x \rangle=1/2$.
Therefore, we obtain
\begin{align} \label{eq:neu_osc_ave}
    P_{\alpha\beta}^{\rm ave} =
    \delta_{\alpha\beta} & - 
    2\sum_{j>k} 
    \Re(U^*_{\alpha j} U_{\beta j} U_{\alpha k} U^*_{\beta k}) \ .
\end{align}
The importance of which will become clear later.    
From Eq.~\ref{eq:neu_osc_prob},
    it appears that the neutrino flavour ratio
    is distance-dependent, 
    implying that astrophysical neutrino sources 
    at different distances would be observed with different flavour ratios.
However, 
    this formula is not directly applicable to
    realistic settings because 
    it is based on the plane-wave approximation
    and the limitations of measurements are not taken into account.
We will show in Section~\ref{sec:flavour_ratio} that, 
    under certain conditions,
    Eq.~\ref{eq:neu_osc_prob} reduces to 
    Eq.~\ref{eq:neu_osc_ave}.
    
In the case that Eq.~\ref{eq:neu_osc_ave} can be applied, 
    we can connect the
    neutrino flavour ratio at source 
    $(f_e^0, f_\mu^0, f_\tau^0)$ to 
    the ratio observed 
    $(f_e^{\rm obs}, f_\mu^{\rm obs}, f_\tau^{\rm obs})$
    through the matrix
    defined in Eq.~\ref{eq:neu_osc_ave}:
\begin{align} \label{eq:no_matrix}
    \begin{bmatrix}
        f_e^{\rm obs} \\
        f_\mu^{\rm obs} \\
        f_\tau^{\rm obs}
    \end{bmatrix}
    =
    \begin{bmatrix}
        0.549 & 0.215 & 0.236 \\
        0.215 & 0.407 & 0.378 \\
        0.236 & 0.378 & 0.386 \\
    \end{bmatrix}
    \begin{bmatrix}
        f_e^0 \\
        f_\mu^0 \\
        f_\tau^0
    \end{bmatrix}
    \quad .
\end{align}
For pion decay with $f_e^0: f_\mu^0: f_\tau^0=1/3:2/3:0$,
Eq.~\ref{eq:no_matrix} yields $f_e^{\rm obs}: f_\mu^{\rm obs}: f_\tau^{\rm obs}\approx0.33: 0.34: 0.33$.
As for the inverted mass ordering
    (IO; parameter values taken from Ref.~\cite{Esteban2024JHEP}),
    we obtain 
    $f_e^{\rm obs}: f_\mu^{\rm obs}: f_\tau^{\rm obs}\approx0.32: 0.34: 0.34$.
Regardless of the choice of the mass
    ordering, the result is in close agreement with equipartition.
In the following, we discuss several conditions under which 
the reduction from Eq.~\ref{eq:neu_osc_prob} 
to Eq.~\ref{eq:neu_osc_ave} is expected to hold 
for astrophysical observations.

\section{Measurements of astrophysical neutrino flavour ratios}
\label{sec:flavour_ratio}

In the following, we discuss several mechanisms that may cause the measured flavour ratio to deviate from the standard prediction given by Eq.~\ref{eq:neu_osc_prob} under realistic astrophysical and experimental conditions. These mechanisms can be divided into three categories. In Sec.~\ref{sec:wave_packet}, we investigate effects intrinsic to neutrino propagation. In Sec.~\ref{sec:size}, we discuss effects related to the physical properties of the neutrino-emitting source. Finally, in Sec.~\ref{sec:detection}, we examine effects arising from experimental limitations.
Although most of these mechanisms have been discussed in previous studies, they are often treated only qualitatively, without a comprehensive assessment of the conditions under which they become relevant, or without being considered specifically in the context of astrophysical neutrinos \citep[e.g.,][]{Giunti2007fnpa.book, Bustamante2015PhRvL, Kersten2016EPJC, Ahlers2018EPJC, Song2021JCAP, Akhmedov2022JHEP}. In this work, we provide a comprehensive and quantitative analysis of these mechanisms and demonstrate their applicability to astrophysical systems.

\subsection{Neutrino oscillation -- wave-packet treatment} \label{sec:wave_packet}

\begin{figure}[t]
    \centering
    \includegraphics[width=0.49\linewidth]{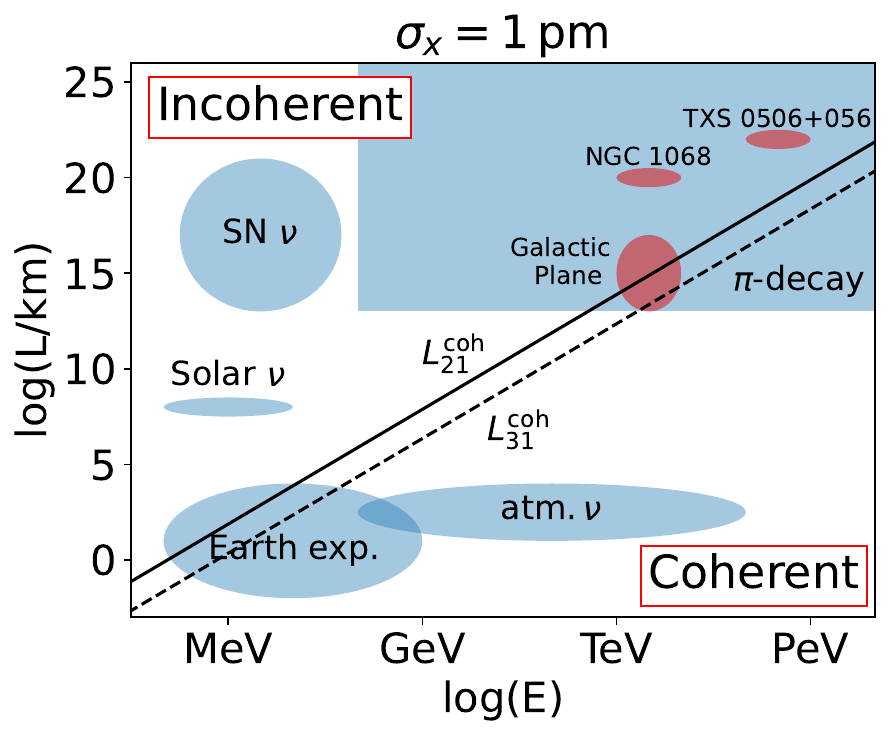}
    \includegraphics[width=0.49\linewidth]{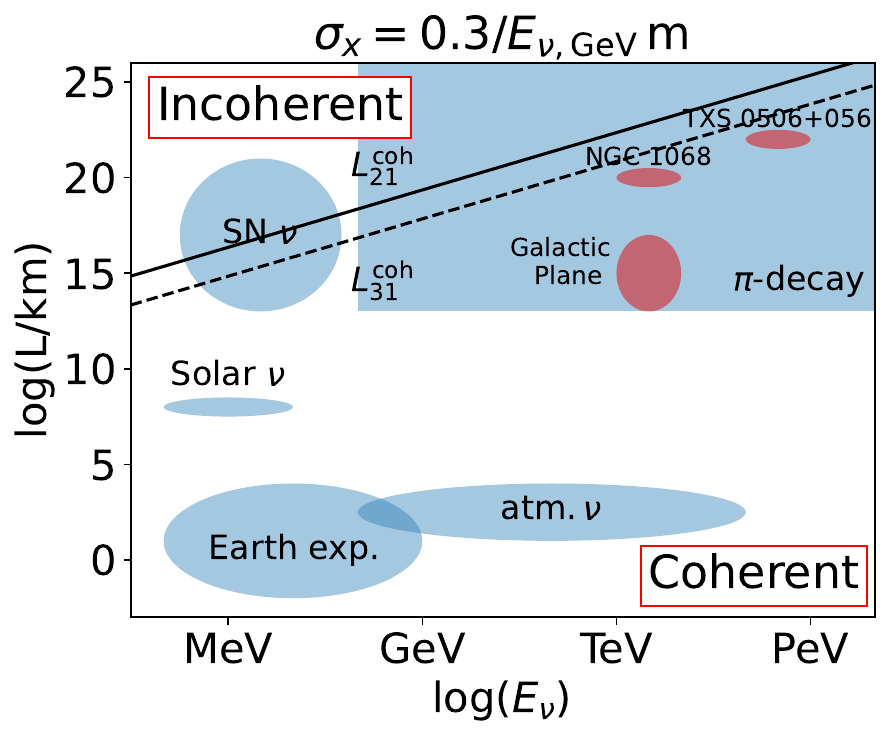}
    \caption{The $L^{\rm coh}_{21}$ (black solid line) and $L^{\rm coh}_{31}$ (black dashed line) lines divide the plots into two regions, where the lower right corner represents the coherent regime and
    the upper left corner represents the incoherent regime.
    To keep the plots clean, the $L^{\rm coh}_{32}$ line is omitted because its value is similar to $L^{\rm coh}_{31}$.
    The lines of transition depend on the size of the neutrino wave packet where we pick $\sigma_x=1\,$pm (left) and $\sigma_x=0.3\,(E_\nu/1\,{\rm GeV})^{-1}$\,m (right) as illustration.
    In the same plots, the blue shaded regions show the main classes of detectable neutrinos, including neutrino experiments on Earth (e.g., reactors and accelerators), atmospheric neutrinos, solar neutrinos, supernova (SN) neutrinos and neutrinos from pion decay. 
    In particular, the red shaded regions show the rough locations of the identified astrophysical neutrino sources in this plot, including the Galactic Plane, NGC 1068, and TXS 0506+056.}
    \label{fig:coh_regime}
\end{figure}

The standard neutrino oscillation formula (Eq.~\ref{eq:neu_osc_prob}) 
is derived under the plane-wave approximation, 
which is valid when the wave packets of the three neutrino mass eigenstates 
sufficiently overlap.
A more realistic description of a neutrino is a wave packet 
with a characteristic size $\sigma_x$, 
rather than a plane wave extending over the entire space.
When a neutrino of a given flavour is produced, 
it is composed of three mass eigenstates, 
which propagate at slightly different group velocities due to their mass differences.
If the neutrino propagates over a sufficiently large distance, 
the three mass eigenstates will become completely separated, 
and the interference between them ceases, 
such that the flavour composition will no longer oscillate during propagation.
Quantitatively, neutrino detection becomes incoherent when 
$\Delta v_{jk} t \gg \sigma_x$, 
which can be rewritten as $ct \approx L\gg E^2\sigma_x/\Delta m^2_{jk}$.
Ref.~\cite{Giunti2007fnpa.book} shows that a Gaussian wave packet 
of size $\sigma_x$ modifies the neutrino oscillation formula as follows:
\begin{align} \label{eq:neu_osc_wp}
    P_{\alpha\beta}^{\rm wp} (L, E)= &
    \delta_{\alpha\beta}  - 
    2 \sum_{j>k} 
    \Re(U^*_{\alpha j} U_{\beta j} U_{\alpha k} U^*_{\beta k}) 
    \nonumber \\
    & + 2\Re{\left[ \sum_{j>k} 
    U^*_{\alpha j} U_{\beta j} U_{\alpha k} U^*_{\beta k}
    \exp \left( -i \frac{\Delta m^2_{jk} L}{2E} \right)  \times 
    \exp{\left[ - \left( \frac{L}{L^{\rm coh}_{jk}} \right)^2 \right]} \right]} \ .
\end{align}
with 
\begin{align}
    L_{jk}^{\rm coh} = \frac{4\sqrt{2}E^2}{|\Delta m^2_{jk}|}\sigma_x \ ,
\end{align}
where $L_{jk}^{\rm coh}$ is the coherence length beyond which the neutrino cannot be coherently detected. 
Substituting the values of $\Delta m^2_{21}$ and $\Delta m^2_{31}$, we obtain $L^{\rm coh}_{\rm 31} \approx 0.7\,{\rm kpc}\,(E/1\,{\rm GeV})^2 (\sigma_x/1\,{\rm cm})$ and 
$L^{\rm coh}_{\rm 21} \approx 25\,{\rm kpc}\,(E/1\,{\rm GeV})^2 (\sigma_x/1\,{\rm cm})$.
As analysed in Ref.~\citep{Kersten2016EPJC}, 
    the spread of wave packets does not change
    the conditions for decoherence and 
    thus Eq.~\ref{eq:neu_osc_wp} still applies
    even when the spread is considered.

The size of neutrino wave packets depends on the production process \citep{Kim1996JKPS, Giunti2007fnpa.book}.
In general, neutrinos produced in denser environments have smaller wave packets, 
as the parent particles are confined to a narrower region of space.
The size of a neutrino produced in pion decay in vacuum can be approximated as
$\sigma_x \sim \tau_\pi / \gamma_\pi\sim 10\,{\rm m}/\gamma_\pi$$\sim 0.3\,{\rm m}\,(E_\nu/1\,{\rm GeV})^{-1}$, where 
    $E_\pi \sim 4E_\nu$ \citep{Akhmedov2012JHEP}.
Similarly, the size of a neutrino produced in muon decay in vacuum is approximately $\sigma_x \sim \tau_\mu / \gamma_\mu \sim 10^3\,{\rm m}/\gamma_\mu \sim 20\,{\rm m}\,(E_\nu/1\,{\rm GeV})^{-1}$, where $E_\mu \sim 3E_\nu$.
From the above estimation, 
    we find that even when the three neutrinos produced in the pion decay and the subsequent muon decay have similar energies, the size of their wave packets can differ by two orders of magnitude.
In contrast, the wave packet size of a neutrino produced 
in the dense environment of a supernova is estimated to be 
in the range $10^{-16}$--$10^{-11}$\,m
\citep{Anada1988PRD,Anada1990PRD,Giunti2007fnpa.book,Kersten2016EPJC}, much smaller than those from decays of free particles.
The plausible values of $\sigma_x$ thus span many orders of magnitude.
Direct experimental measurements of neutrino wave packet sizes are challenging.
One of the first such measurements constrained the spatial extent of a neutrino 
produced in beryllium-7 decay to be at least 6.2\,pm \citep{Smolsky2025Natur}.
Figure~\ref{fig:coh_regime} illustrates the regimes in $L$ and $E$ 
under which neutrino detection becomes incoherent,
with $\sigma_x=1\,$pm and $\sigma_x=0.3\,{\rm m}
\,(E_\nu/1\,{\rm GeV})^{-1}$ to represent neutrinos produced in dense environments and pion decay in vacuum, respectively.
Low-energy neutrinos reach the incoherent regime at shorter propagation lengths,
as the difference in group velocities between mass eigenstates is larger at lower energies.
Different classes of neutrino sources are indicated by the shaded regions,
and the implications for astrophysical neutrinos are discussed in 
Section~\ref{sec:discuss}.


\begin{figure}
    \centering
    \includegraphics[width=0.49\linewidth]{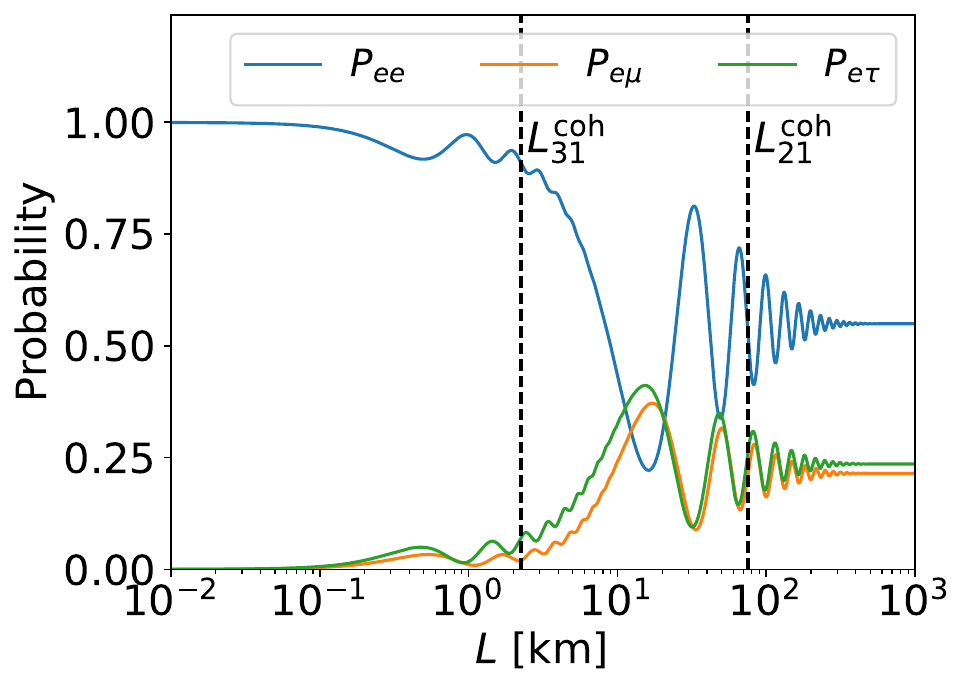}
    \includegraphics[width=0.49\linewidth]{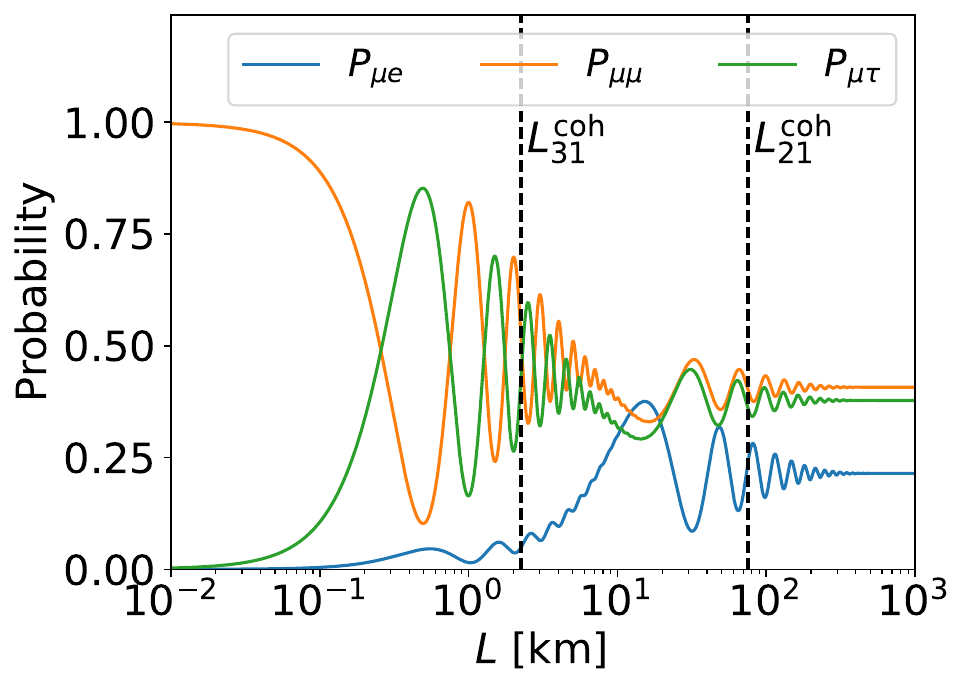}
    \includegraphics[width=0.49\linewidth]{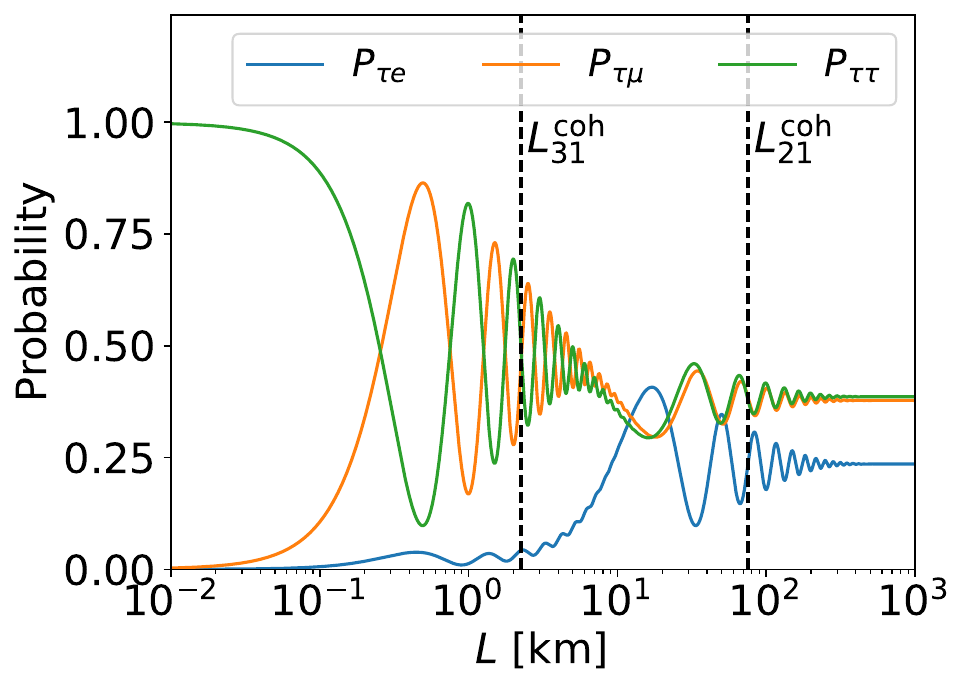}
    \caption{The transition probability when the neutrino is treated as a wave packet. These plots are calculated using Eq.~\ref{eq:neu_osc_wp}, with $\sigma_x=1\,$pm and $E=1\,$MeV.
    The transition probability converges to 
    $P^{\rm ave}_{\alpha\beta}$ at large $L$.
    The following oscillation parameters are adopted:
    $\Delta m^2_{21} = 7.49\times10^{-5}\,{\rm eV}^2$,
    $\Delta m^2_{31} = 2.513\times10^{-3}\,{\rm eV}^2$,
    $\theta_{12}=33.68^\circ$,
    $\theta_{23}=43.3^\circ$,
    $\theta_{13}=8.56^\circ$, and
    $\delta_{\rm CP}=212^\circ$ (NO)
    \citep{Esteban2024JHEP}.
    }
    \label{fig:p_coh_pm}
\end{figure}

In Figure~\ref{fig:p_coh_pm}, 
    we show an example of neutrino oscillation in which the coherence length is considered, with 
    $\sigma_x=1\,$pm and $E=1\,$MeV.
The interference between
    $\nu_3$-$\nu_1$ and 
    $\nu_3$-$\nu_2$ are first damped
    after $L$ surpasses $L_{31}^{\rm coh}$ and $L_{32}^{\rm coh}$
    ($L_{31}^{\rm coh} \approx L_{32}^{\rm coh}$).
When $L\gtrsim10\,$km, only 
    $\nu_1$ and $\nu_2$ are still 
    interfering such that only one
    frequency mode can be observed.
When $L\gg L_{21}^{\rm coh}$,
    the neutrino becomes completely
    incoherent and no oscillation can be observed.
Mathematically, when 
    $L \gg L_{jk}^{\rm coh}$,
    the exponential term in
    Eq.~\ref{eq:neu_osc_wp} is damped.
In the limit $L \gg L_{jk}^{\rm coh}$, 
    the result coincides with the average transition probability $P_{\alpha\beta}^{\rm ave}$ introduced in Eq.~\ref{eq:neu_osc_ave}.


\subsection{Size of the neutrino source and its radial motion} \label{sec:size}

In this section, we discuss how certain properties of the neutrino source affect the measured neutrino flavour ratio.
We consider that 
    the neutrino emitting source has a finite size $\Delta L$, rather than being a hypothetical point source.
We also assume that this neutrino emitting region is transparent to the emitted neutrinos, meaning that neutrinos do not interact with this region in any ways.
Since the detector does not distinguish between neutrinos travelled for different distances,
    neutrinos emitted at different locations within the zone are integrated together in the measurement,
    such that the measured transition probability is modified into
\begin{align} \label{eq:neu_osc_size}
    \langle P^{\rm std}_{\alpha\beta}(L, E) \rangle_{\phi_L}
    = 
    \int_{L_0}^{L_0+\Delta L} {\rm d}L'
    P_{\alpha\beta}^{\rm std}(L', E)
    \phi_L(L') \ ,
\end{align}
where $\phi_L(L')$ is the weight function that describes the emissivity distribution of the neutrino source.
In the simplest case where the emission is spatially uniform,
    we have $\phi_L(L) = 1/\Delta L$.
With $\phi_L(L) = 1/\Delta L$,
    Eq.~\ref{eq:neu_osc_size} can be
    solved analytically
\begin{align} \label{eq:neu_osc_size_uni}
    \langle P^{\rm std}_{\alpha\beta}(L, E) \rangle_{\phi_L}^{\rm uni} = & 
    \delta_{\alpha\beta}  - 
    2 \sum_{j>k} 
    \Re(U^*_{\alpha j} U_{\beta j} U_{\alpha k} U^*_{\beta k}) 
    \nonumber \\
    & + 2\Re{ \sum_{j>k} 
    U^*_{\alpha j} U_{\beta j} U_{\alpha k} U^*_{\beta k}
    \frac{i2E}{\Delta m^2_{jk} \Delta L}
    \exp \left( -i \frac{\Delta m^2_{jk} L_0}{2E} \right) 
    \left[ \exp \left( -i \frac{\Delta m^2_{jk} \Delta L}{2E} \right)
    - 1 \right]
    } \ .
\end{align}
\begin{figure}
    \centering
    \includegraphics[width=0.49\linewidth]{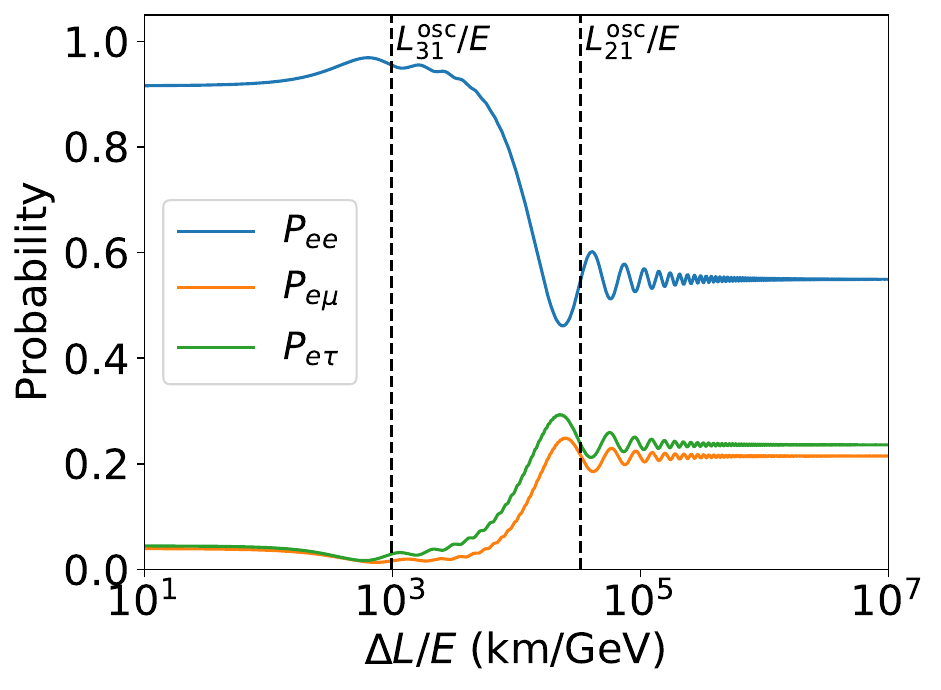}
    \includegraphics[width=0.49\linewidth]{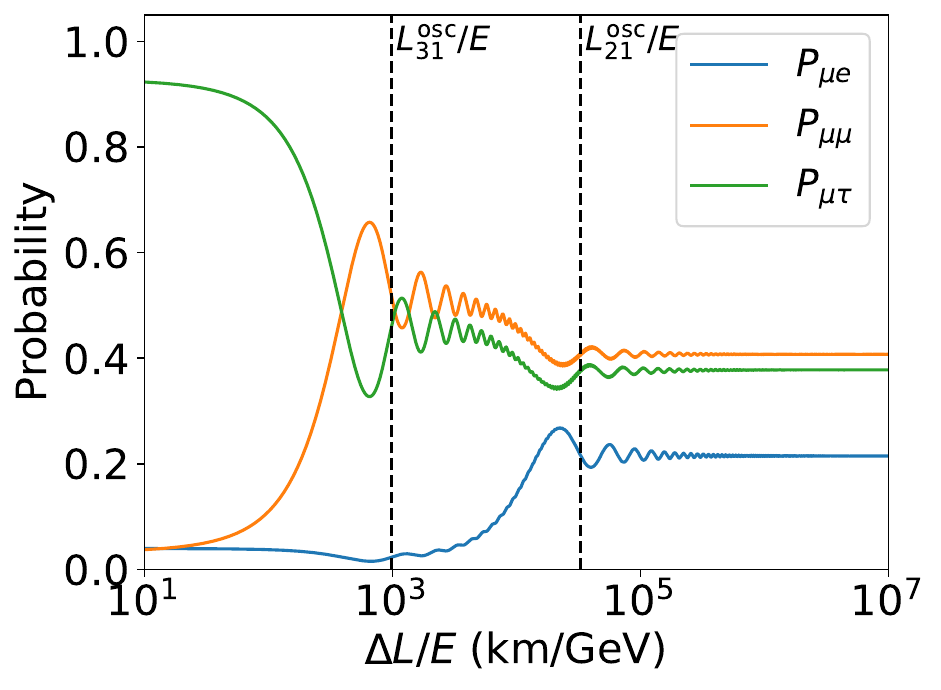}
    \includegraphics[width=0.49\linewidth]{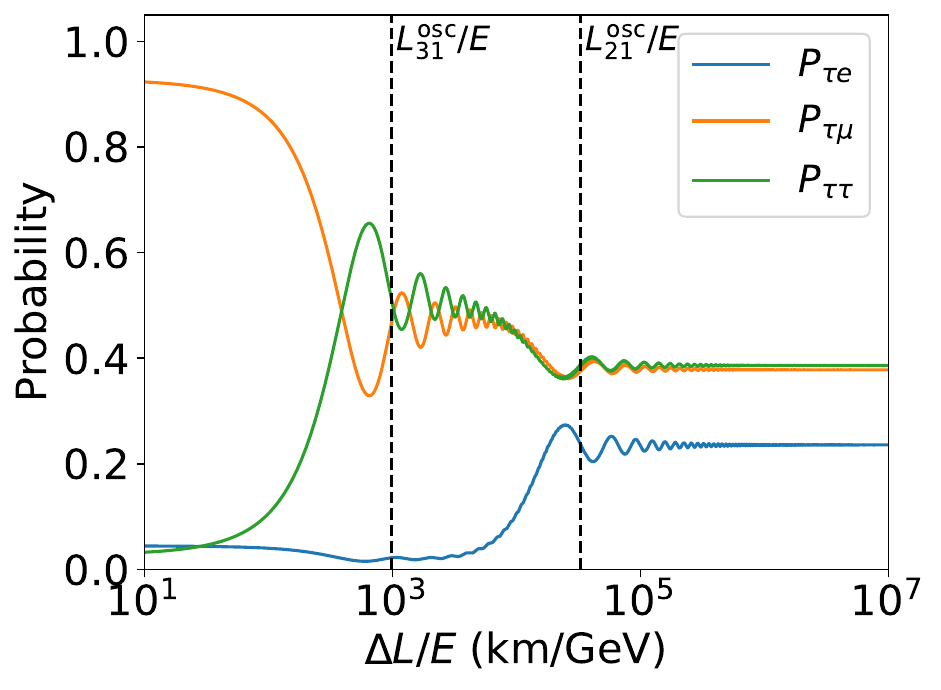}
    \caption{The transition probability when considering the size of the neutrino emitted. These plots are calculated using Eq.~\ref{eq:neu_osc_size_uni} with $L_0/E = 4\pi/\Delta m^2_{21}$. The transition probability converges to 
    $P^{\rm ave}_{\alpha\beta}$ at large $\Delta L/E$.
    The following oscillation parameters are adopted:
    $\Delta m^2_{21} = 7.49\times10^{-5}\,{\rm eV}^2$,
    $\Delta m^2_{31} = 2.513\times10^{-3}\,{\rm eV}^2$,
    $\theta_{12}=33.68^\circ$,
    $\theta_{23}=43.3^\circ$,
    $\theta_{13}=8.56^\circ$, and
    $\delta_{\rm CP}=212^\circ$ (NO)
    \citep{Esteban2024JHEP}.
    }
    \label{fig:p_size}
\end{figure}

Figure~\ref{fig:p_size} shows the neutrino oscillation pattern 
when the finite size of the neutrino emitter is taken into account.
Here we set $L_0/E = 4\pi/\Delta m^2_{21}$ such that 
$P_{ee}:P_{e\mu}:P_{e\tau} \approx 1:0:0$ at $\Delta L = 0$.
The value of $L_0/E$ determines the flavour ratio at $\Delta L = 0$ and 
we also note that Eq.~\ref{eq:neu_osc_size_uni} is periodic in $L_0/E$.
The choice of $L_0/E$ is not particularly important for the discussion here because we are primarily interested in the large-$\Delta L$ regime in which the result is independent of the value of $L_0/E$, as will be shown below.
When $\Delta L$ is small, the result reduces to 
the standard oscillation formula for point-like emitter and detector.
As $\Delta L$ becomes comparable to 
$L_{31}^{\rm osc}$ and $L_{32}^{\rm osc}$, 
the flavour composition begins to deviate from the standard picture, 
as the oscillation modes associated with 
$\nu_1$-$\nu_3$ and $\nu_2$-$\nu_3$ mixing are washed out 
by the finite size of the emitter.
As $\Delta L$ increases further and becomes comparable to $L_{21}^{\rm osc}$, 
the oscillations between $\nu_1$ and $\nu_2$ are also averaged out.
In the limit $\Delta L \gg L^{\rm osc}_{jk}$, 
all oscillation modes are averaged out 
and the measured flavour composition reaches a stable value.
Mathematically, this is because the third term on
    the right hand side of Eq.~\ref{eq:neu_osc_size_uni}
    vanishes when $\Delta L$ is large.

Due to the low detection rate of neutrinos, neutrino detectors usually accumulate data for a long period of time.
If the neutrino source has a radial velocity, its position is constantly changing throughout the observation, which could result in a modified transition probability similar to a finite-size neutrino emitter described above.
The most common type of radial velocity is the recession velocity caused by cosmological expansion.
In the low redshift limit, we have
    $v_r \approx zc$, where
    $v_r$ is the recession velocity and 
    $z$ is the redshift.
The distance receded within an observational period $t_{\rm obs}$ is 
    $v_r t_{\rm obs} \sim 10^{12}\,{\rm km}\,(z/0.01)(t_{\rm obs}/10\,{\rm yr})$.
If $v_r t_{\rm obs} \gg L^{\rm osc}_{jk}$, the measured transition probability can be approximated by the averaged formula.

\subsection{Detection: the spatial extent of detectors and the energy bandwidth of data} \label{sec:detection}
In this section, we discuss two aspects of a measurement that could change the observed flavour ratio---the size of detectors and the energy bandwidth of data\footnote{In neutrino observations, because of the low detection rate of neutrinos, data are usually integrated over a wide energy range that exceeds the energy resolution of a single event. Therefore, this factor depends on how data are processed rather than the intrinsic property of a detector.}.
We model their effects as follow:
\begin{align} \label{eq:neu_osc_dec}
    \langle P^{\rm std}_{\alpha\beta}(L, E) \rangle_{\phi_L^D, \phi_E}
    = 
    \int\int {\rm d} L' {\rm d}E'
    P_{\alpha\beta}^{\rm std}(L', E')
    \phi^{\rm D}_L(L') \,\phi_E(E') \ ,
\end{align}
where $\phi^{\rm D}_L(L')$ and $\phi_{\rm E}(E')$ are the normalised weight functions related to the position-dependent detection efficiency and the energy bandwidth effect, respectively.
Neglecting $\phi_{\rm E}(E')$ for the moment, it can be seen that Eq.~\ref{eq:neu_osc_dec} has the same mathematical structure as Eq.~\ref{eq:neu_osc_size}.
Therefore, the analysis and conclusion made in Section~\ref{sec:size} can be directly transferred to the size of detectors.
That is, if the size of a detector is much larger than the oscillation length, the transition probability can be approximated by the averaged transition probability.
Below, we focus on the effect
    of the energy bandwidth.
    
The energy-dependent weight function 
    $\phi_E(E')$ consists of two parts, 
    the detector's response 
    $\phi^{\rm D}_E(E')$
    and 
    the neutrino energy spectrum of the source $F_\nu(E)$, i.e.~$\phi_E(E') \propto F_\nu(E')\phi^{\rm D}_E(E')$.
The function has to be normalized such that
    $\int {\rm d}E' \,\phi_E(E') = 1$.
We first consider the simplest case where 
    the neutrino spectrum is flat 
    (${\rm d}F_\nu/{\rm d}E = 0$)
    and the
    response function is uniform for 
    neutrinos with energies in between $E_{\rm min}$ and $E_{\rm max}$
    (${\rm d}\phi^{\rm D}_E/{\rm d}E=0$).
For mathematical convenience, 
    $E_{\rm min}$ and $E_{\rm max}$ are parameterised to be 
    $E_{\rm min} = E_0/(1+\eta)$ and 
    $E_{\rm max} = E_0(1+\eta)$, where 
    $\eta \geq 0$.
Noted that $\Delta E=E_{\rm max}-E_{\rm min}$, Eq.~\ref{eq:neu_osc_dec} becomes
\begin{align} \label{eq:neu_osc_ener_uni}
    \langle P^{\rm std}_{\alpha\beta}(L, E) \rangle_{\phi_E}^{\rm uni}
    =  \frac{1}{\Delta E} \int^{E_0(1+\eta)}_{E_0/(1+\eta)} 
    {\rm d} E' \,
    P_{\alpha\beta}^{\rm std}(L, E') \ . 
\end{align}
Before diving into the analytical or 
    numerical results, 
    we first predict what we would expect.
When the energy bandwidth is narrow, 
    i.e.~$\eta\approx0$, 
    Eq.~\ref{eq:neu_osc_ener_uni} simply recovers
    the standard oscillation formula.
When the energy bandwidth becomes larger,
    the integral essentially averages over the 
    oscillatory function 
    (reminded that $P^{\rm std}_{\alpha\beta}$ contains only sine functions), which leads to a result
    similar to the averaged transition probability $P^{\rm ave}_{\alpha\beta}$.
The condition that marks this transition
    is when $\Delta m^2_{jk} L/(2E_{\rm min})-
    \Delta m^2_{jk}L/(2E_{\rm max}) = 2\pi$,
    namely when the integral is over one cycle.
The above condition can be rewritten into
    $\eta \approx \eta^{\rm crit}_{jk} \equiv L^{\rm osc}_{jk}(E_0)/L$.
However, since the integrals in Eq.~\ref{eq:neu_osc_ener_uni} 
    looks something like
    $\int \sin(1/E)\, {\rm d}E$, the width of each
    cycle is not the same, so it does not exactly average
    out even when $\Delta E$ is large.
Moreover, when $E$ exceeds a certain value, 
    the sine function does not even behave as an
    oscillating function.
This happens when $\Delta m^2_{jk} L /(2E_{\rm max}) < 2\pi$, which can be rewritten as 
    $\eta > 1/\eta^{\rm crit}_{jk}$.
When $E$ is sufficiently large, terms that contain
    $\sin (\Delta m^2_{jk} L/2E)$ or 
    $\sin^2 (\Delta m^2_{jk} L/2E)$ all vanish,
    leaving only the Kronecker delta function
    (see Eq.~\ref{eq:neu_osc_prob}).
This is because neutrinos with higher energy have
    longer oscillation length.
If the propagation distance is shorter than the 
    oscillation length, these neutrinos do not oscillate significantly before reaching the detector.
If $\Delta E$ is wide enough that includes
    many neutrinos with very high energy,
    the integral will be dominated by 
    these non-oscillating neutrinos that 
    Eq.~\ref{eq:neu_osc_ener_uni} results in a Kronecker delta function.

Base on the above analysis, we can categorise 
    the results of 
    Eq.~\ref{eq:neu_osc_ener_uni} into different regimes.
In the small $\eta$ limit where 
    $\eta \ll \eta^{\rm crit}_{jk}$,
    it results in the standard oscillation formula.
In the large $\eta$ limit where
    $\eta \gg 1/\eta^{\rm crit}_{jk}$, 
    it results in a Kronecker delta function.
In the middle regime where $\eta$ is in between
    $\eta^{\rm crit}_{jk}$ and $1/\eta^{\rm crit}_{jk}$, we have to further divide it into
    two scenarios: 
    1) $\eta^{\rm crit}_{jk} < 1$ or 
       $\eta^{\rm crit}_{jk} < 1/\eta^{\rm crit}_{jk}$; and
    2) $\eta^{\rm crit}_{jk} \geq 1$ or 
       $\eta^{\rm crit}_{jk} \geq 1/\eta^{\rm crit}_{jk}$.
In the first scenario, 
    the energy resolution is neither too small to be ignored nor too large to be dominated by high-energy neutrinos.
This results in the averaging of the oscillating function in Eq.~\ref{eq:neu_osc_ener_uni}, which results in approximately the averaged transition probability $P^{\rm ave}_{\alpha\beta}$.
In the second scenario, 
    the energy resolution is somewhat small but it extends over to the high-energy, non-oscillating
    neutrinos.
These two factors compete with each other and 
    the result can only be computed numerically.
A more detailed explanation of the above analysis can be found in Appendix~\ref{app1}.

Figure~\ref{fig:energy} shows the electron neutrino transition probability 
as a function of $\eta$.
We consider six cases with 
$L/E_0 = (4\pi/\Delta m^2_{21}) \times N$, 
where $N=10^{3}, 10^{2}, 10^1, 1, 10^{-1},$ and $10^{-2}$.
The value of $L/E_0$ is chosen such that 
the flavour ratio at $\eta = 0$ satisfies 
$P_{ee}:P_{e\mu}:P_{e\tau}\approx1:0:0$ for all values of $N$.
In the first three cases, corresponding to 
Figures~\ref{fig:energy}(a)--(c), we have 
$\eta^{\rm crit}_{jk} < 1$, and the three regimes 
predicted above are clearly identifiable.
Of particular interest is the intermediate regime, 
in which the transition probability is well approximated by $P^{\rm ave}_{\alpha\beta}$.
A larger $L/E_0$, or equivalently a smaller $\eta^{\rm crit}_{jk}$, 
results in a broader intermediate regime with 
a more stable averaged value (see Figure~\ref{fig:energy}(a) and (b)).
In comparison, in Figure~\ref{fig:energy}(c), where $\eta^{\rm crit}_{21}=0.1$, 
the intermediate `platform' is relatively narrow 
and the oscillation amplitude is considerably larger.
Figure~\ref{fig:energy}(d) corresponds to the transitional case 
where $\eta^{\rm crit}_{21}=1$, 
in which the intermediate platform no longer exists.
For larger values of $\eta^{\rm crit}_{jk}$, 
the intermediate regime reduces to a transitional region 
connecting the small-$\eta$ and large-$\eta$ limits.

\begin{figure}
    \centering
    \includegraphics[width=0.49\linewidth]{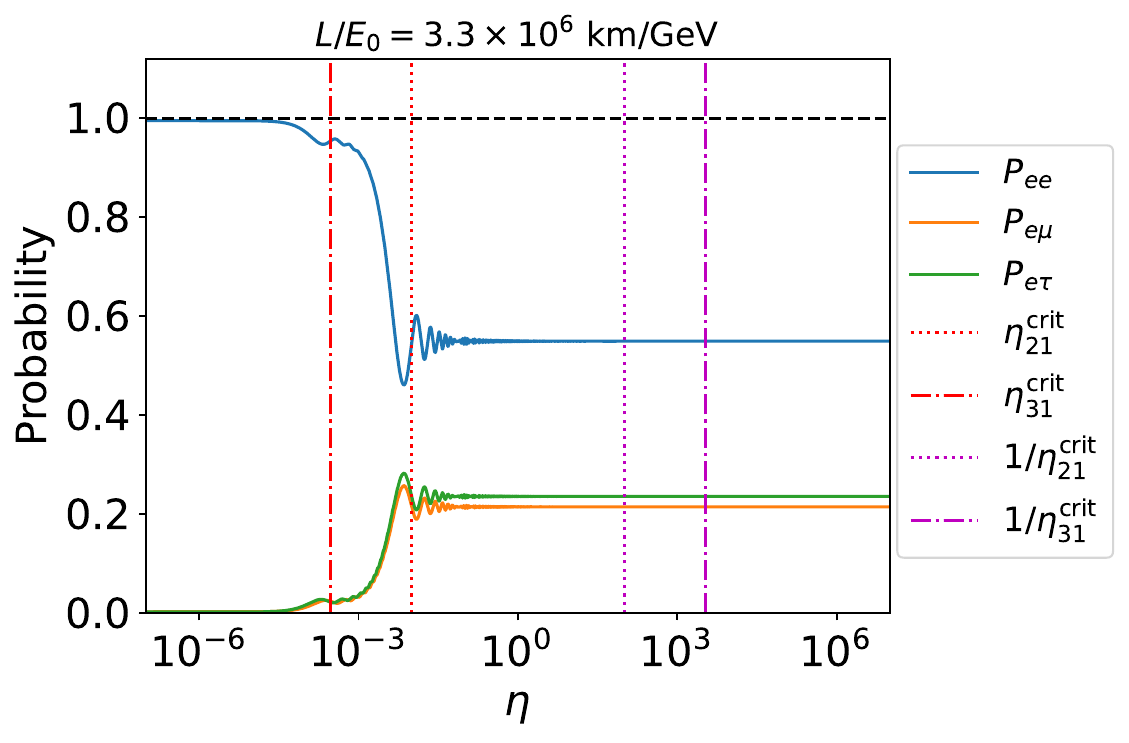}
    \includegraphics[width=0.49\linewidth]{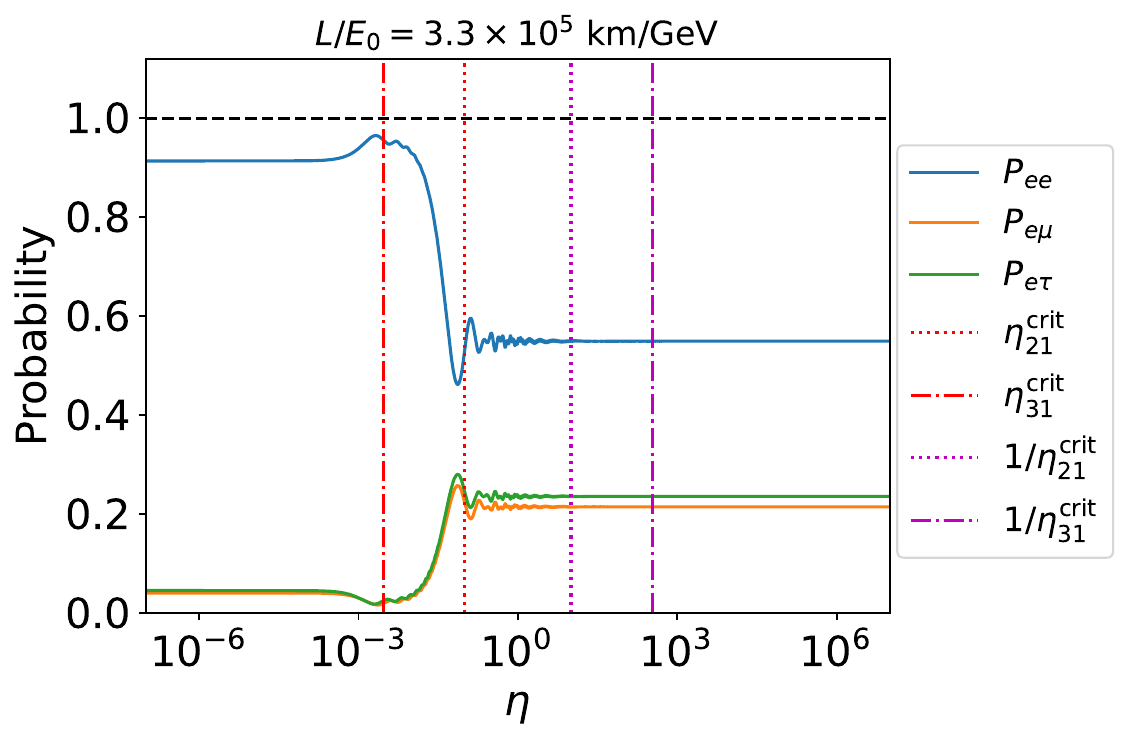}
    \includegraphics[width=0.49\linewidth]{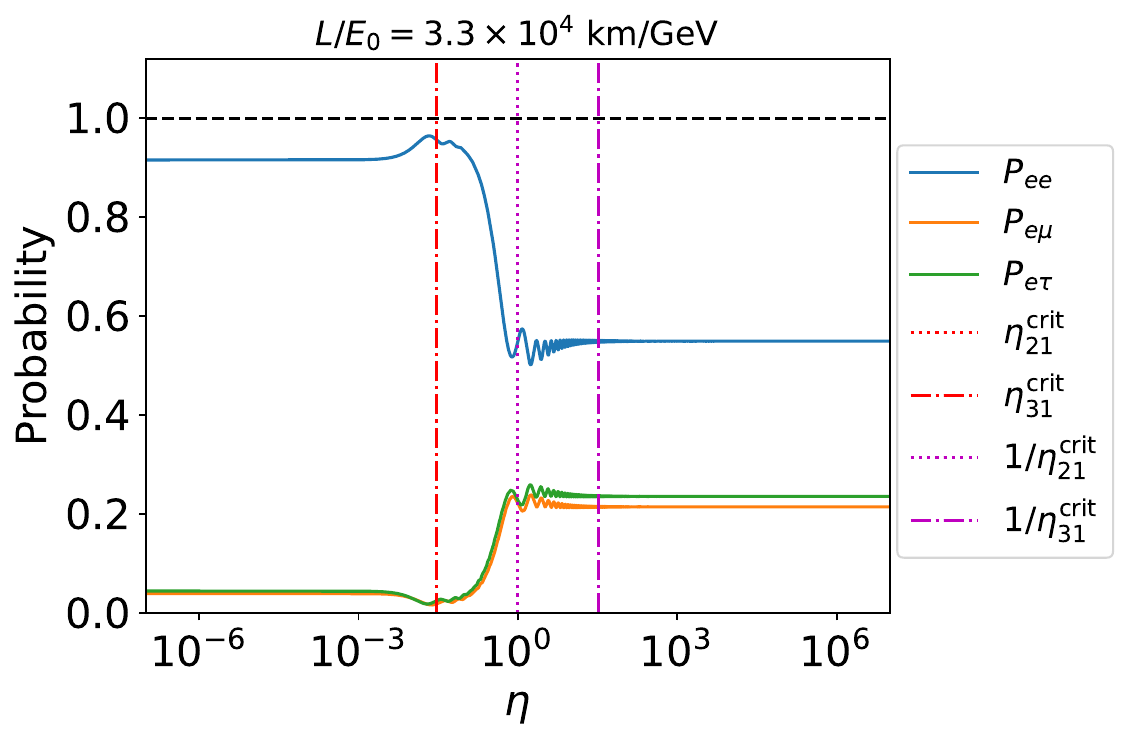}
    \includegraphics[width=0.49\linewidth]{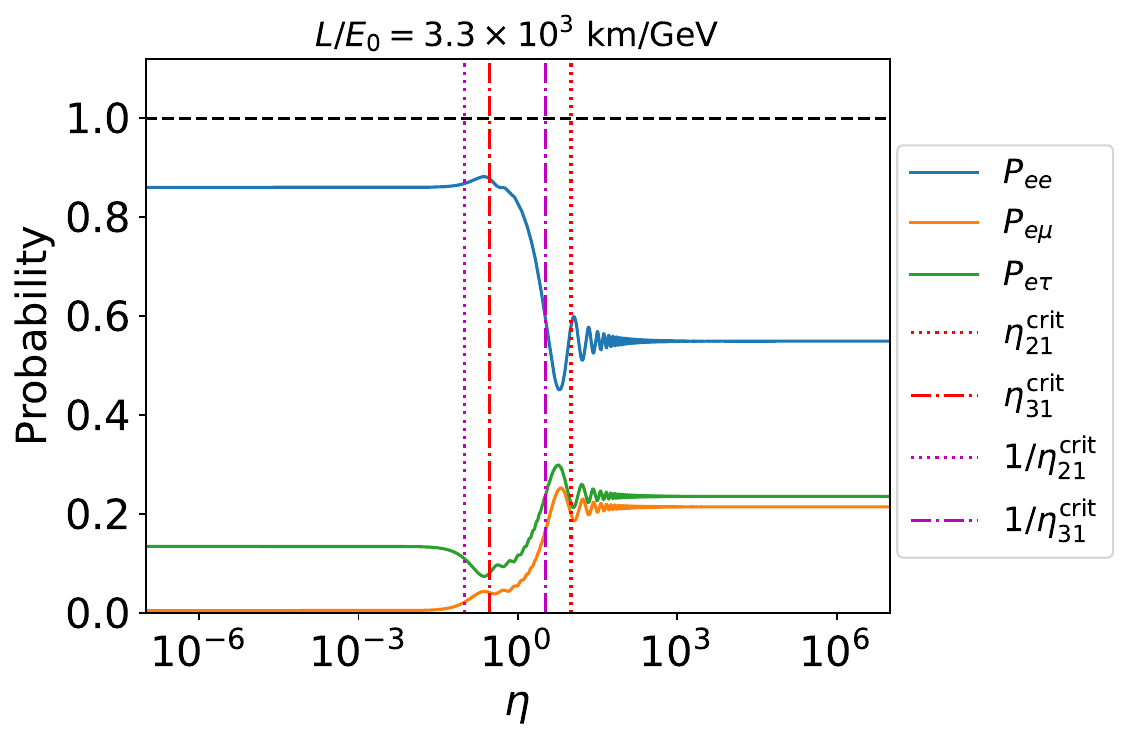}
    \caption{The transition probability when considering the energy bandwidth of a measurement.
    The neutrino spectrum follows a power law with index $p=2$.
    The transition probability converges to 
    $P^{\rm ave}_{\alpha\beta}$ at large $\eta$.
    The following oscillation parameters are adopted:
    $\Delta m^2_{21} = 7.49\times10^{-5}\,{\rm eV}^2$,
    $\Delta m^2_{31} = 2.513\times10^{-3}\,{\rm eV}^2$,
    $\theta_{12}=33.68^\circ$,
    $\theta_{23}=43.3^\circ$,
    $\theta_{13}=8.56^\circ$, and
    $\delta_{\rm CP}=212^\circ$ (NO)
    \citep{Esteban2024JHEP}.}
    \label{fig:pl_2}
\end{figure}

\begin{figure}
    \centering
    \includegraphics[width=0.49\linewidth]{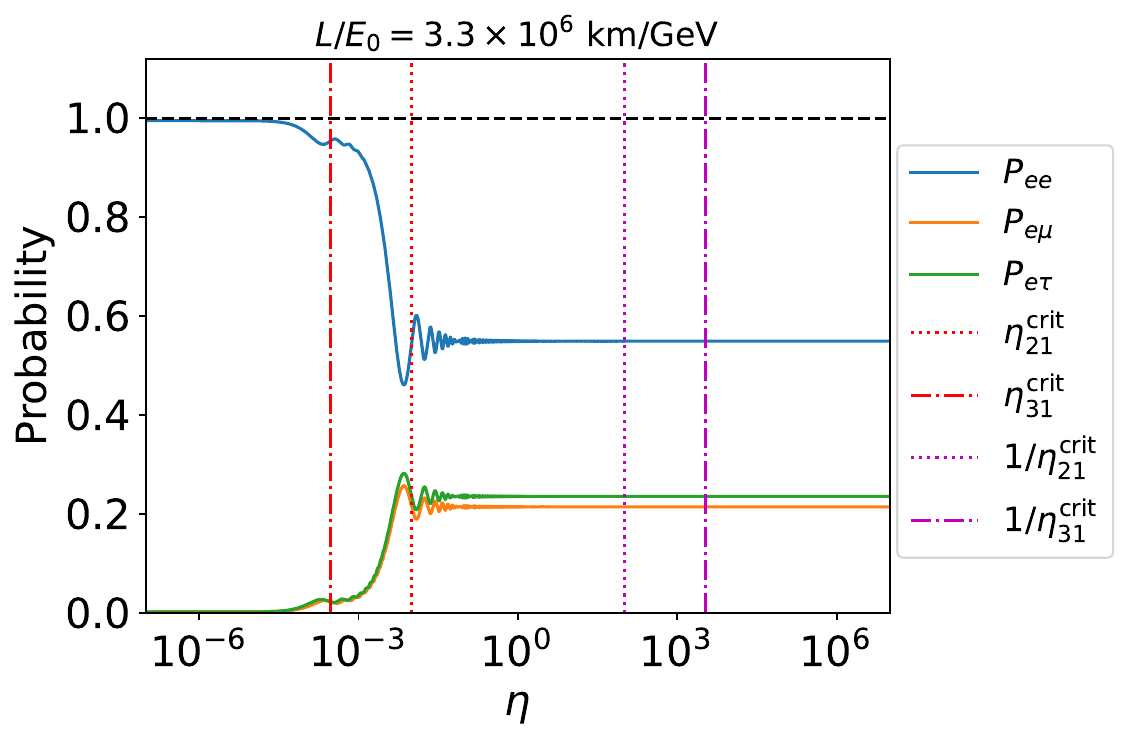}
    \includegraphics[width=0.49\linewidth]{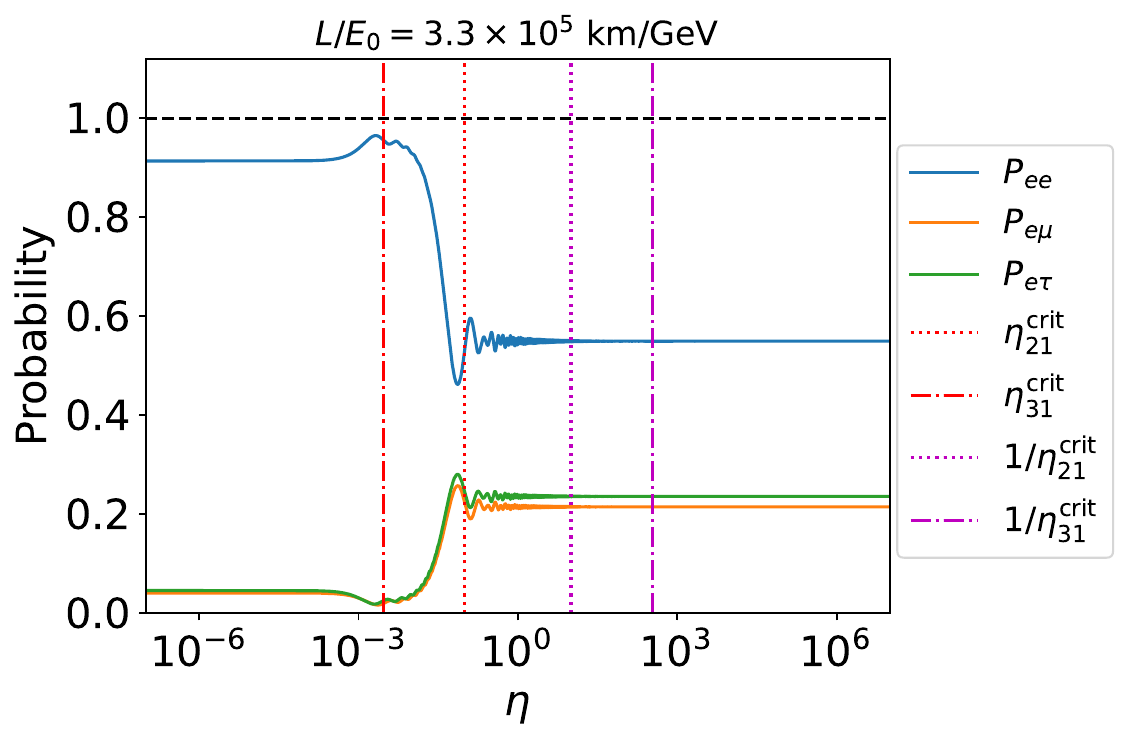}
    \includegraphics[width=0.49\linewidth]{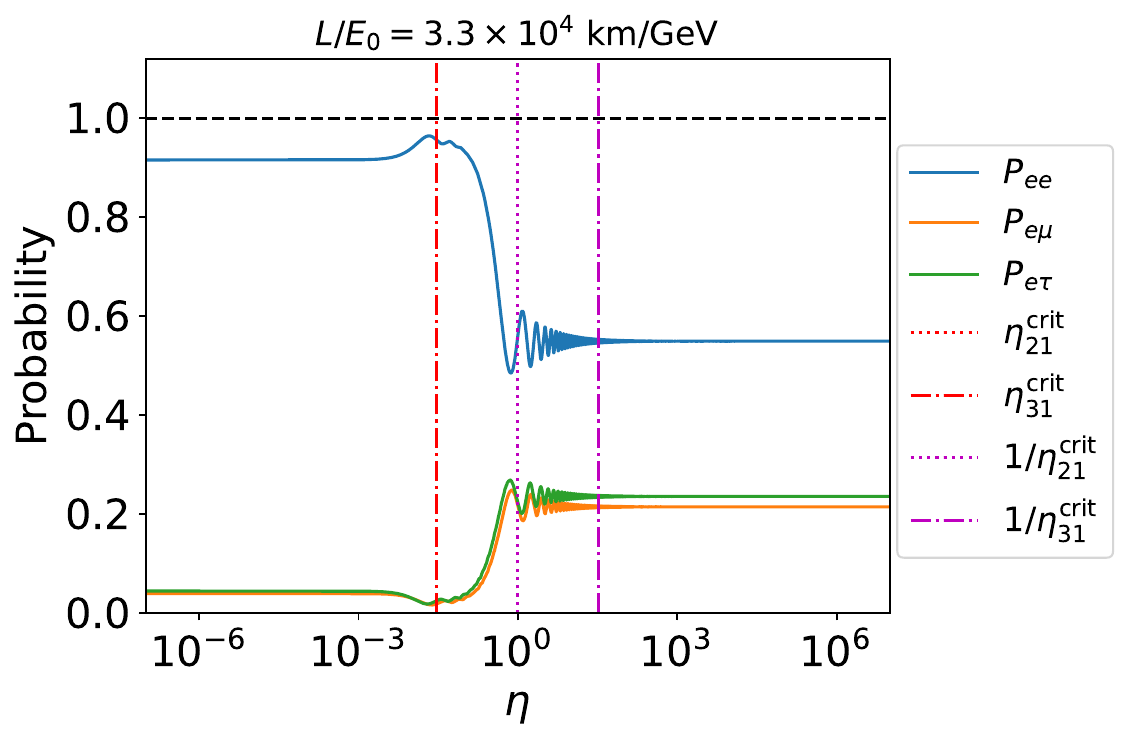}
    \includegraphics[width=0.49\linewidth]{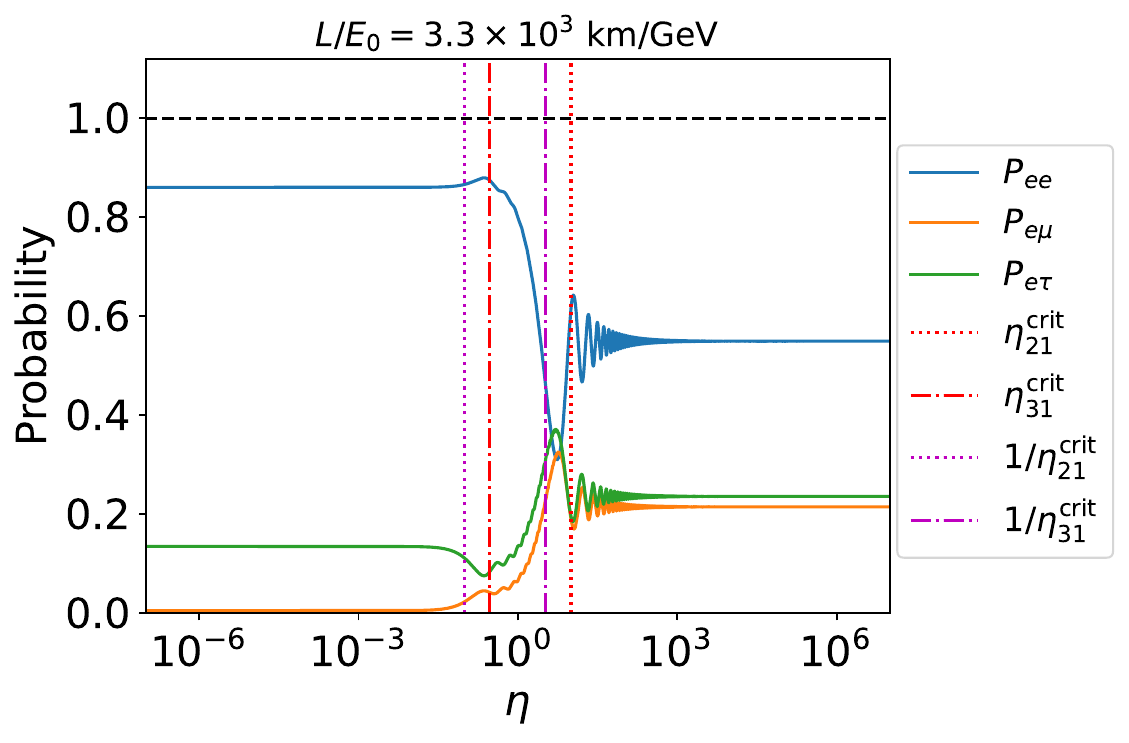}
    \caption{The transition probability when considering the energy bandwidth of a measurement.
    The neutrino spectrum follows a power law with index $p=3$.
    The transition probability converges to 
    $P^{\rm ave}_{\alpha\beta}$ at large $\eta$.
    The following oscillation parameters are adopted:
    $\Delta m^2_{21} = 7.49\times10^{-5}\,{\rm eV}^2$,
    $\Delta m^2_{31} = 2.513\times10^{-3}\,{\rm eV}^2$,
    $\theta_{12}=33.68^\circ$,
    $\theta_{23}=43.3^\circ$,
    $\theta_{13}=8.56^\circ$, and
    $\delta_{\rm CP}=212^\circ$ (NO)
    \citep{Esteban2024JHEP}.}
    \label{fig:pl_3}
\end{figure}

In the above calculation, 
    we assumed that 
    the neutrino source has a flat spectrum that
    extends to infinite energy.
In reality, a neutrino source typically
    emits more low-energy neutrinos than the
    high-energy ones.
The most common functional form for a particle spectrum is a power law.
We perform the same calculation with
    $F_\nu \propto E^{-p}$ and
    the results are shown in 
    Figure~\ref{fig:pl_2} and \ref{fig:pl_3},
    where $p=2$ and $p=3$, respectively.
The results do not change dramatically for 
    small $\eta$, but differ significantly
    for large $\eta$.
The most noticeable result is that 
    the transition probability converges 
    to $P^{\rm ave}_{\alpha\beta}$
    even at large $\eta$.
This is because the contribution from
    high-energy neutrinos are suppressed
    due to the power-law spectrum.
Implications of these calculations are 
    discussed in Section~\ref{sec:discuss}.
\begin{figure}
    \centering
    \includegraphics[width=0.49\linewidth]{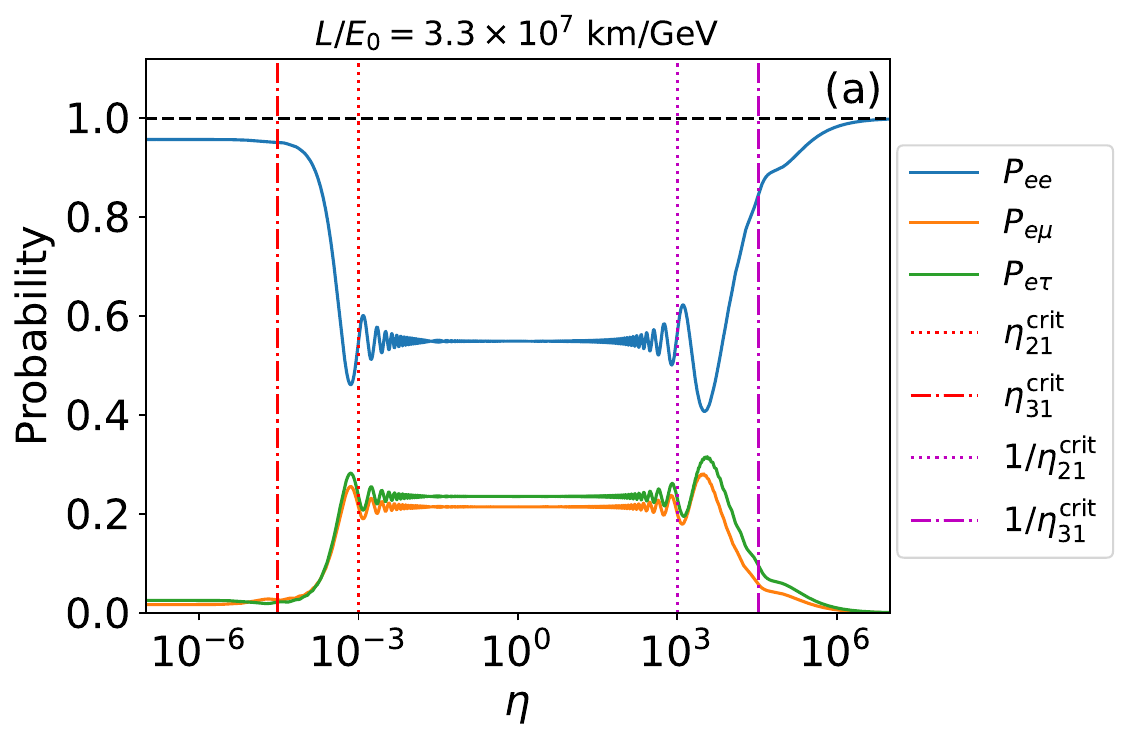}
    \includegraphics[width=0.49\linewidth]{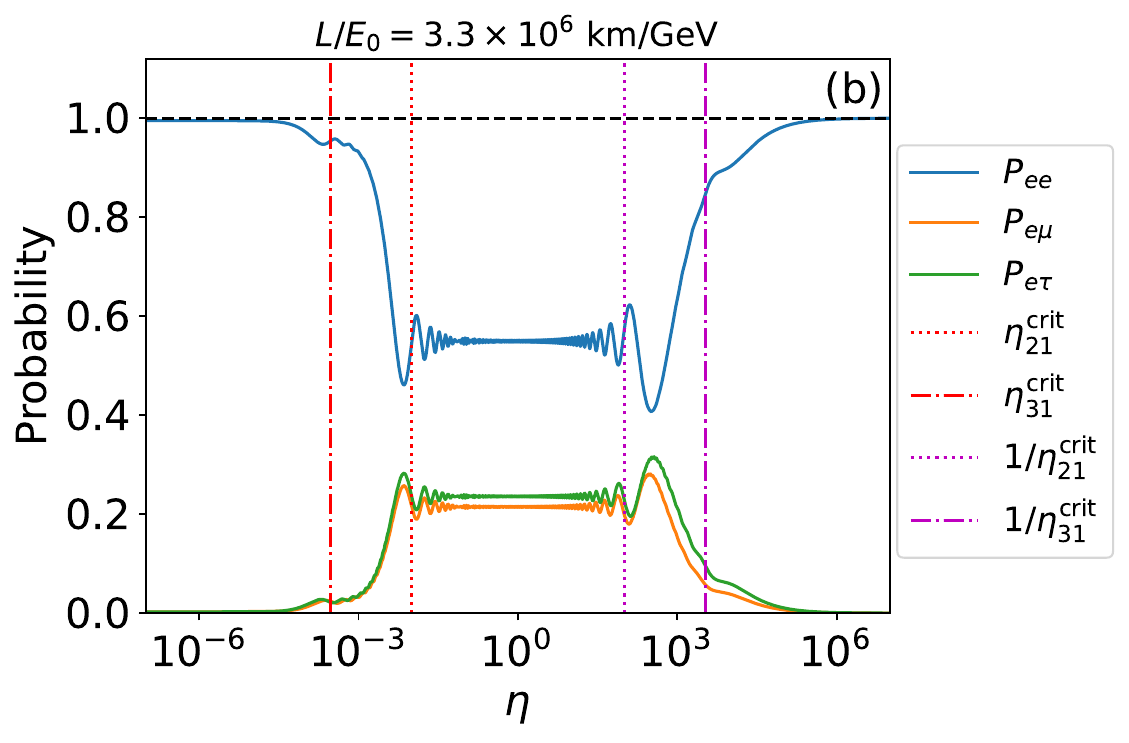}
    \includegraphics[width=0.49\linewidth]{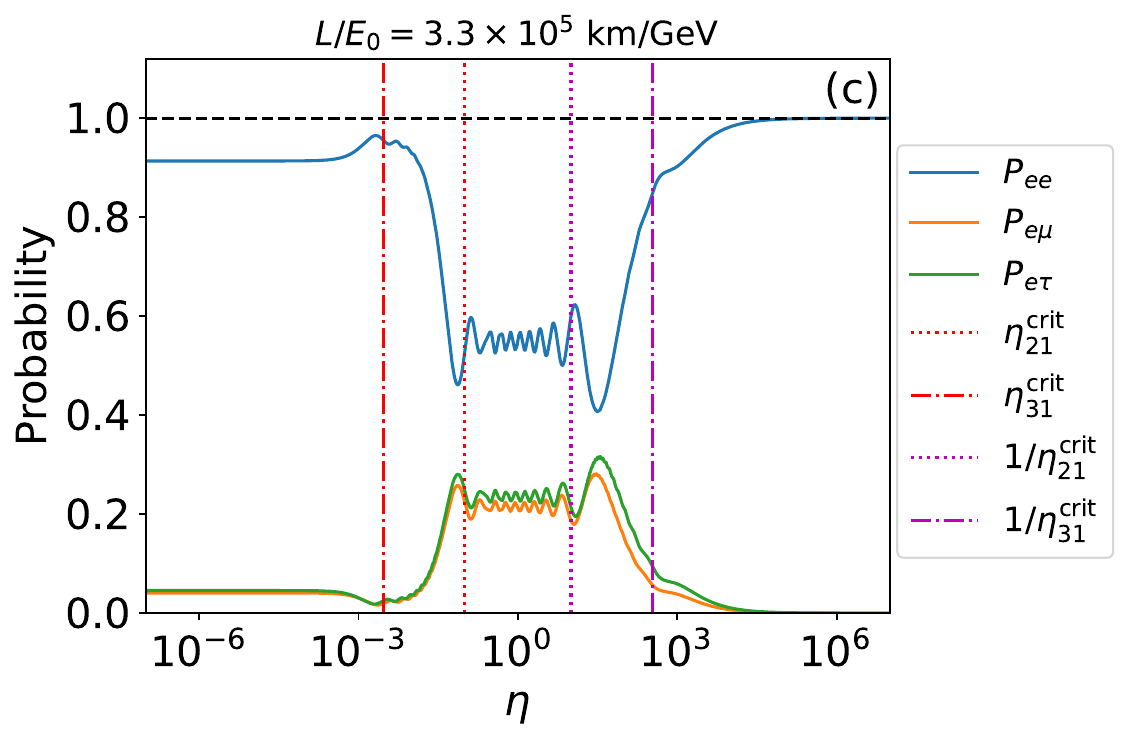}
    \includegraphics[width=0.49\linewidth]{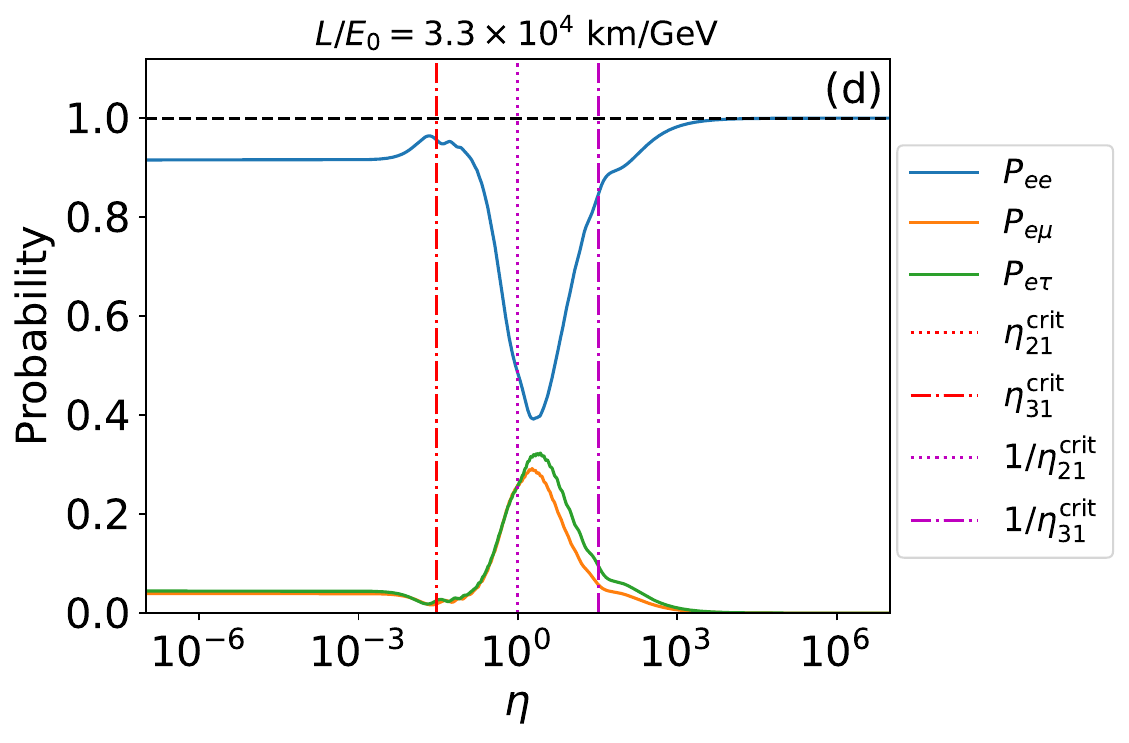}
    \includegraphics[width=0.49\linewidth]{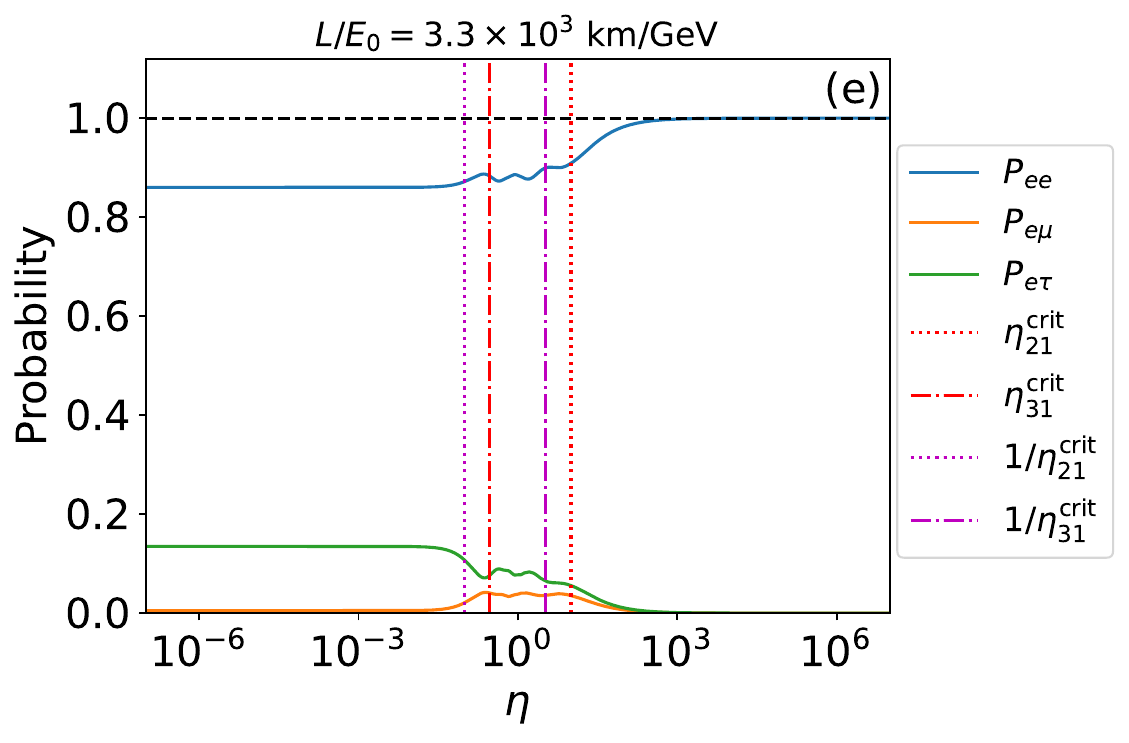}
    \includegraphics[width=0.49\linewidth]{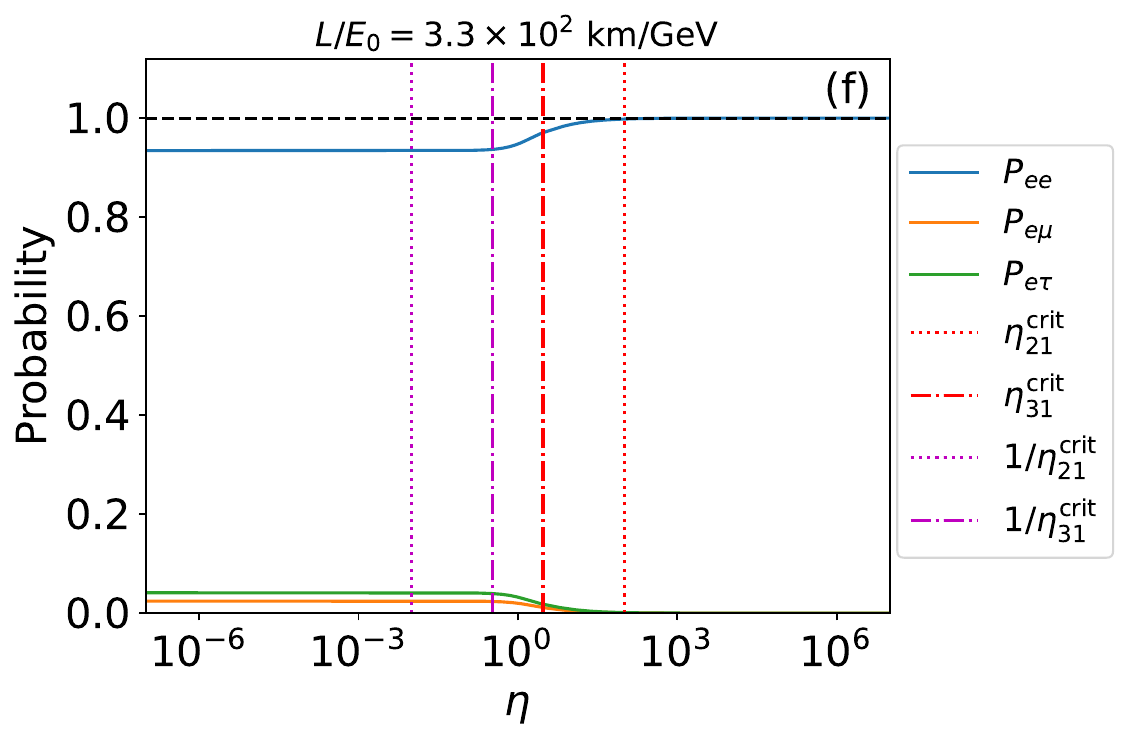}
    \caption{The transition probability when considering the energy bandwidth of a measurement. The neutrino spectrum is assumed to be flat. These plots are calculated using Eq.~\ref{eq:neu_osc_ener_uni}.
    (a-f) correspond to different values of 
    $L/E_0$ as shown in each panel.
    The relatively flat platform in (a--c) corresponds to the values of averaged transition probability 
    $P^{\rm ave}_{\alpha\beta}$.
    The following oscillation parameters are adopted:
    $\Delta m^2_{21} = 7.49\times10^{-5}\,{\rm eV}^2$,
    $\Delta m^2_{31} = 2.513\times10^{-3}\,{\rm eV}^2$,
    $\theta_{12}=33.68^\circ$,
    $\theta_{23}=43.3^\circ$,
    $\theta_{13}=8.56^\circ$, and
    $\delta_{\rm CP}=212^\circ$ (NO)
    \citep{Esteban2024JHEP}.}
    \label{fig:energy}
\end{figure}

\clearpage


\section{Implications on the measurements of flavour ratio of astrophysical neutrinos} \label{sec:discuss}

\begin{figure}
    \centering
    \includegraphics[width=0.99\linewidth]{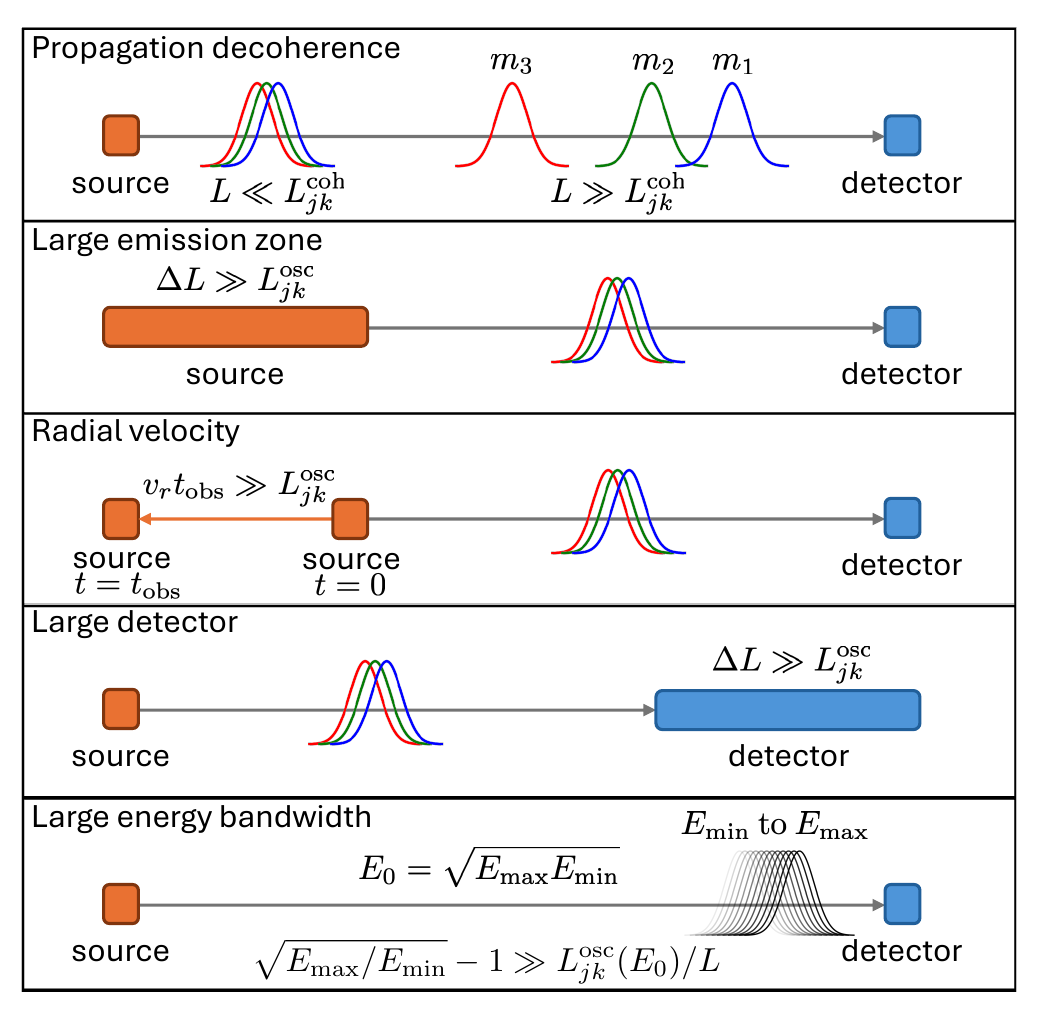}
    \caption{Schematic summary of the five conditions that would justify the averaged transition probability formula.
    From top to bottom are 
    propagation decoherence ($L\gg L^{\rm coh}_{jk}$),
    large emission zone ($\Delta L \gg L^{\rm osc}_{jk}$),
    radial velocity ($v_r t_{\rm obs} \gg L^{\rm osc}_{jk}$),
    large detector ($\Delta L \gg L^{\rm osc}_{jk}$),
    and large energy bandwidth ($\eta \gg \eta^{\rm crit}_{jk}$).
    The energy-bandwidth condition 
    $\eta \gg \eta^{\rm crit}_{jk}$ is rewritten 
    into 
    $\sqrt{E_{\rm max}/E_{\rm min}}-1 \gg 
    L^{\rm osc}_{jk}(E_0)/L$
    to make the figure more self-explanatory.}
    \label{fig:schematic}
\end{figure}

In Section~\ref{sec:flavour_ratio}, we analyse how the coherence length, 
    the size of the emitter, 
    the radial velocity of the source,
    and the limitations of measurements (detector size and energy bandwidth) affect the transition probability that we measure.
Interestingly, all of them converge to the 
    averaged transition probability
    under specific conditions.
They can be summarised into five conditions
    (also summarised schematically in Figure~\ref{fig:schematic}):
\begin{enumerate}
    \item The propagation length is much larger than the coherence length ($L \gg L^{\rm coh}_{jk}$).
    \item The size of the emission zone is much larger than the oscillation length 
    ($\Delta L \gg L^{\rm osc}_{jk}$).
    \item The distance travelled by the source during the observation is much larger than the oscillation lengths ($v_rt_{\rm obs} \gg L^{\rm osc}_{jk}$).
    \item The size of the detector is much larger than the oscillation length 
    ($\Delta L \gg L^{\rm osc}_{jk}$).
    \item The energy bandwidth of the data is sufficiently large 
    ($\eta \gg \eta^{\rm crit}_{jk}$) and ideally the neutrino spectrum is steep.
\end{enumerate}

If any one of these conditions is satisfied, 
the measured flavour ratio is expected to be consistent 
with the oscillation-averaged transition probability.
While these conditions all yield the same formula, 
their underlying physical origins are distinct.
The first condition arises from a propagation effect, 
whereas the second is related to the properties of the source.
The third condition results from a combination of source properties 
and experimental limitations, 
while the fourth and fifth conditions are essentially experimental in nature.
The first two conditions can be regarded as intrinsic, 
in the sense that they are independent of the detector properties.
If a system satisfies only the third, fourth, and/or fifth condition, 
it may in principle be possible to remove their influence 
by reducing the energy bandwidth, size of the detector, and observation time.

Once the validity of the averaged transition probability is established, the expected flavour composition at Earth can be readily obtained from any given initial flavour composition using Eq.~\ref{eq:no_matrix}.
When applying Eq.~\ref{eq:no_matrix}, careful attention must be paid 
to the definition of the flavour ratio at the source.
If the neutrino production site is free from neutrino interactions, 
the flavour ratio at the source is equivalent to 
the flavour ratio at production.
If, however, neutrino interactions are non-negligible 
within or in the vicinity of the production site, 
the flavour ratio at the source should be taken as 
the flavour ratio at the point where the neutrinos 
have completely escaped the interacting region.
For example, a neutrino produced at the core of the Sun 
is subject to matter effects during propagation through the solar interior, 
most notably the Mikheyev-Smirnov-Wolfenstein (MSW) effect 
\citep{Mikheev1986NCimC}.
In such cases, the flavour ratio at the source should be defined 
as the flavour ratio upon exit from the solar surface, 
where the neutrinos begin to propagate freely through space.
Consequently, the neutrino flavour ratio to be substituted 
into Eq.~\ref{eq:no_matrix} may differ from 
the flavour ratio at the point of production.

Although the five conditions are derived under idealised assumptions, 
such as uniform emission and energy- and location-independent detection rates, 
they establish the minimal conditions that must be satisfied 
in order to apply the oscillation-averaged transition probability formula.
In the following, we address two questions:
Do astrophysical neutrinos typically satisfy 
    one or more of these conditions?
Does the oscillation-averaged transition probability 
    remain applicable when the physical conditions deviate 
    from those assumed in the idealised calculation?
While high-energy astrophysical neutrinos produced in pion decay 
are the primary focus of this work, 
the analysis presented above is applicable to neutrino sources 
at any distance and across any energy scale.
We extend our discussion to supernova neutrinos, 
which represent another major class of astrophysical neutrinos 
at lower energies ($\sim$\,MeV), at the end of this section.

\textit{High-energy astrophysical neutrinos}---NGC 1068 being the first static neutrino source detected by IceCube \citep{IceCube22Sci}, we take its approximate distance and neutrino energy spectrum as the reference for our discussion below.
High-energy astrophysical neutrinos are primarily produced in pion decay and muon decay.
Neutrinos produced in the decay of these highly relativistic particles result in a wave packet of size $\sigma_x\sim \tau_\pi/\gamma_\pi \sim 10\,{\rm m}/\gamma_\pi$, or $\sigma_x\sim \tau_\mu/\gamma_\mu \sim 10^3\,{\rm m}/\gamma_\mu$ \citep{Akhmedov2012JHEP}.
As shown in the right panel of Figure~\ref{fig:coh_regime},
    most of the astrophysical sources remain
    in the coherent regime, though it is close to the transition region.
For sources located beyond 1\,Gpc, it is possible that
    the neutrinos they emit become incoherent when they
    reach the Earth, but that also depends on the energy
    of interest.
Yet the incoherence may only affect the neutrinos
    from pion decay but not muon decay, as the latter has 
    a wave packet size two orders of magnitude larger than
    the former.
For high-energy neutrinos from NGC 1068, the incoherence of neutrino oscillation has little effect to the transition probability.

We next compare the sizes of the emitter and detector 
with the neutrino oscillation lengths.
For TeV neutrinos, the oscillation lengths are 
$L^{\rm osc}_{21} \approx 3.3\times10^7\,{\rm km}\,(E/1\,{\rm TeV})$ and 
$L^{\rm osc}_{31} \approx 10^6\,{\rm km}\,(E/1\,{\rm TeV})$.
Even for large-scale detectors such as IceCube, 
the physical extent is only $\sim$1\,km, 
which is many orders of magnitude smaller than the oscillation lengths.
The size of the emission zone is considerably more uncertain, 
and different models may predict vastly different values.
In the case of NGC 1068, the inferred size of the emission zone 
spans the range $10^{8}$--$10^{12}\,$km 
across different models
\citep[e.g.,][]{Fang2023ApJ, Fiorillo2024ApJ, Saurenhaus2026PRD, Das2026arXiv}, 
which is at least comparable to, and potentially much larger than, 
the relevant oscillation lengths.
Nevertheless, the degree of uniformity of the emission 
within the emitting zone is poorly constrained.
Given the large uncertainties in the properties of the emission zone, 
this condition does not constitute the most robust argument 
for applying the oscillation-averaged transition probability.

NGC 1068 was confirmed as a neutrino point source only after 
accumulating over ten years of data \citep{IceCube22Sci}.
Located at redshift $z\approx0.0038$, NGC\,1068 has a recession velocity of 
$v_r \approx 1{,}100\,{\rm km}\,{\rm s}^{-1}$ \citep{Bland-Hawthorn1997Ap&SS}.
Over an observation period of ten years, the source recedes by 
$\Delta L \sim 3.5\times10^{11}\,{\rm km}\,(t_{\rm obs}/10\,{\rm yr})$,
which far exceeds the relevant oscillation lengths.
To suppress this effect, the observation duration would need to be 
reduced to no more than a few hours, 
which is not feasible given the detection rates of current detectors such as IceCube.
The combination of the recession velocity and the required exposure time 
therefore provides a robust justification for the use of 
the oscillation-averaged transition probability.

Finally, we examine the energy bandwidth condition.
For a source at a distance of 10\,Mpc emitting primarily at TeV energies, 
the critical $\eta$ are 
$\eta^{\rm crit}_{21} \sim 10^{-13}\,(E/1\,{\rm TeV})(L/10\,{\rm Mpc})^{-1}$
and 
$\eta^{\rm crit}_{31} \sim 10^{-14}\,(E/1\,{\rm TeV})(L/10\,{\rm Mpc})^{-1}$.
The typical range of $\eta$ for current neutrino detectors 
is of order $1$--$100$, 
which lies significantly above $\eta^{\rm crit}_{jk}$ 
and well below $1/\eta^{\rm crit}_{jk}$.
Therefore, for any smooth neutrino energy spectrum, 
such as a power law, 
it is reasonable to expect that the measured transition probability 
is well approximated by the oscillation-averaged transition probability.
For example, the neutrino spectrum of NGC 1068 can
    be described by a power law with index 
    $p \sim3.2-3.4$ \citep{IceCube22Sci, IceCube2026ApJ}, and thus a neutrino flavour ratio study of 
    NGC 1068 with $\eta \sim 1-10$ is expected to be
    consistent with the averaged transition probability.

In summary, high-energy astrophysical neutrinos likely remain coherent 
upon arrival at the detector, but may not hold for those originated beyond Gpc distance.
Given that the properties of the emission regions is highly uncertain, any arguments that rely on the properties of the emission regions may not be considered as a strong argument.
Lastly, the cosmological recession velocity and the energy bandwidth arguments provide valid justifications to the use of the averaged transition probability for NGC 1068, and most of the extragalactic sources.

\textit{Supernova neutrinos}---We consider a Galactic supernova event 
producing primarily MeV-scale neutrinos, 
which represents a principal target for the Hyper-Kamiokande detector.
As discussed above, neutrinos produced in supernovae have small wave packets 
owing to the dense environment of the progenitor.
Depending on the model, the wave packet size ranges from 
$10^{-16}$\,m to $10^{-11}$\,m 
\citep{Anada1988PRD,Anada1990PRD,Giunti2007fnpa.book,Kersten2016EPJC}.
The corresponding coherence lengths are
\begin{align}
    L^{\rm coh}_{31} &\approx 2\,{\rm km} 
    \left(\frac{E}{1\,{\rm MeV}}\right)^2
    \left(\frac{\sigma_x}{1\,{\rm pm}}\right), \\
    L^{\rm coh}_{21} &\approx 75\,{\rm km} 
    \left(\frac{E}{1\,{\rm MeV}}\right)^2
    \left(\frac{\sigma_x}{1\,{\rm pm}}\right).
\end{align}
Since the distance to even the nearest potential Galactic supernova 
far exceeds these coherence lengths, 
supernova neutrinos are guaranteed to arrive at the detector 
in an incoherent state.

One assumption underlying the model presented in Section~\ref{sec:size} 
is that the emission zone is transparent to neutrinos.
During a supernova, however, the environment is extremely dense, 
and neutrinos undergo significant interactions with both matter 
and other neutrinos \citep{Mirizzi2016NCimR}.
This substantially complicates the picture, 
and the model we presented may not adequately capture the physical conditions 
within a supernova environment.
Consequently, the emission properties of supernova neutrinos 
do not provide a reliable basis for applying 
the oscillation-averaged transition probability.
The production and transport of supernova neutrinos is a complex process and 
we refer the reader to 
Ref.~\cite{Mirizzi2016NCimR} and \cite{Janka2017book} for further details.

Stars in the Milky Way have typical radial velocities 
of order $10$--$100\,{\rm km\,s}^{-1}$.
Assuming that the radial velocity does not change significantly 
at the onset of the supernova, 
we adopt the stellar radial velocity as a proxy 
for the radial velocity of the supernova.
The duration of significant neutrino emission 
is of order $10\,{\rm ms}$ to $10\,{\rm s}$
\citep{Mirizzi2016NCimR}, such that
\begin{align}
    v_r t_{\rm obs} \sim 0.1\,{\rm km}
    \left(\frac{v_r}{10\,{\rm km\,s}^{-1}}\right)
    \left(\frac{t_{\rm obs}}{10\,{\rm ms}}\right)
    \sim 10^3\,{\rm km}
    \left(\frac{v_r}{100\,{\rm km\,s}^{-1}}\right)
    \left(\frac{t_{\rm obs}}{10\,{\rm s}}\right).
\end{align}
For comparison, the oscillation lengths of MeV neutrinos are 
$L^{\rm osc}_{21} \approx 33\,{\rm km}\,(E/1\,{\rm MeV})$ 
and 
$L^{\rm osc}_{31} \approx 1\,{\rm km}\,(E/1\,{\rm MeV})$.
Whether the travelled distance accumulated during the observation 
exceeds the oscillation lengths therefore depends sensitively on 
the radial velocity of the progenitor star, 
the duration of the neutrino burst, 
and the neutrino energy.

Lastly, we examine the energy bandwidth condition.
Given $E=1\,$MeV and $L=10\,$kpc,
    we obtain 
    $\eta^{\rm crit}_{21}\sim10^{-16}(E/1\,{\rm MeV})(L/10\,{\rm kpc})^{-1}$ and 
    $\eta^{\rm crit}_{31}\sim10^{-17}(E/1\,{\rm MeV})(L/10\,{\rm kpc})^{-1}$.
Due to the small critical values, 
    the energy bandwidth argument can
    also justify the averaged transition probability.
In conclusion, the averaged transition probability is intrinsically correct for supernova neutrinos due to incoherence, while the radial velocity and energy bandwidth argument might further support such an approximation.

\section{Conclusions}
The measured flavour ratio of high-energy astrophysical neutrinos ($\gtrsim$\,GeV) 
is expected to be close to equipartition.
This expectation rests on two widely adopted assumptions:
1)~astrophysical neutrinos are predominantly produced 
    via pion and muon decays, and
2)~the measured transition probability can be well approximated 
    by the oscillation-averaged transition probability.
The commonly invoked justifications for the second assumption include 
the large distances to the sources and the limited energy resolution of detectors.
While these justifications are valid to a certain extent, 
particularly within the parameter space relevant to 
astrophysical neutrino experiments, 
the conditions under which they hold are seldom quantified.
In this work, we quantified in detail the conditions 
required for the oscillation-averaged transition probability to be applicable, 
encompassing the neutrino wave packet size, 
the production mechanism, 
the neutrino energy, 
the propagation distance, 
the energy spectrum of the source, 
and the detector specifications.
For the oscillation-averaged transition probability to be applicable, 
the source or the measurement must satisfy at least one of the following conditions:
\begin{enumerate}
    \item The length of propagation is much larger the coherence length 
    ($L \gg L^{\rm coh}_{jk}$).
    \item The size of the emitter is much larger than the oscillation length ($\Delta L \gg L^{\rm osc}_{jk}$).
    \item The radial distance travelled by the source during an observation is much larger than the oscillation lengths ($v_r t_{\rm obs} \gg L^{\rm osc}_{jk}$).
    \item The size of the detector is much larger than the oscillation length ($\Delta L \gg L^{\rm osc}_{jk}$).
    \item The energy bandwidth of the experiment is sufficiently large 
    ($\eta \gg \eta^{\rm crit}_{jk}$) and ideally the neutrino spectrum is steep.
\end{enumerate}

Although the present work focuses primarily on high-energy astrophysical neutrinos, 
with a brief discussion of supernova neutrinos, 
the analysis is broadly applicable to most neutrino-emitting systems, 
including atmospheric, reactor, and accelerator neutrinos.
Researchers can apply the conditions derived above to their own systems of interest 
and assess whether the transition probability may be modified by any of these factors.

Among many factors, we summarise below some of the most promising factors that assure the validity of the averaged transition probability.
In the context of high-energy astrophysical neutrino experiments, 
the large distances to the sources result in small values of $\eta^{\rm crit}$, 
and we demonstrate that the energy bandwidth of the data 
typically provides a robust justification for the oscillation-averaged approximation.
Furthermore, given the long exposure time required to confirm a neutrino source, 
the oscillation-averaged transition probability can also be justified 
for most TeV extragalactic neutrino sources on the basis of 
the cosmological recession velocity, assuming an exposure time of $\sim$10\,yr.
In cases where the neutrino wave packet is small, 
as in supernova neutrinos, 
the propagation length may exceed the coherence length, 
such that neutrinos arrive at the detector in an incoherent state.
In this regime, the measured transition probability is intrinsically 
equal to the oscillation-averaged value, 
rather than being a consequence of experimental limitations---a key distinction from the arguments presented above.
This work provides a systematic and quantitative account of 
the conditions that must be satisfied in order to apply 
the oscillation-averaged transition probability, 
thereby establishing a rigorous foundation for future flavour ratio studies 
seeking to identify deviations from this standard prediction.
    


\vspace{6pt}

\funding{This research received no external funding.}

\dataavailability{
No new data were created
or analyzed in this study. Data sharing is not applicable to this article.}

\acknowledgments{I thank Jane Sinan Long for proofreading the manuscript and provide valuable comments. 
I thank Ming-Chung Chu for the useful scientific discussion related to this manuscript.
During the preparation of this manuscript, the author used ChatGPT to improve the readability of the text. The authors have reviewed and edited the output and take full responsibility for the content of this publication.}


\conflictsofinterest{The authors declare no conflicts of interest.}






\appendixtitles{no} 
\appendixstart
\appendix
\section[\appendixname~\thesection]{Further analysis of the results in Section 3.3} \label{app1}
In this appendix, we will explain Eq.~\ref{eq:neu_osc_ener_uni} and 
    the results shown in Figure~\ref{fig:energy}
    analytically and graphically.
First, we express explicitly the integral
    in Eq.~\ref{eq:neu_osc_ener_uni}:
\begin{align} \label{eq:neu_osc_ener_e}
    \langle P_{\alpha\beta} (L, E_0) \rangle_{\Delta E}^{\rm uni} & =
    \delta_{\alpha\beta} - 
    4 \sum_{j>k} 
    \Re(U^*_{\alpha j} U_{\beta j} U_{\alpha k} U^*_{\beta k})
    \frac{1}{\Delta E}\int^{E_{\rm max}}_{E_{\rm min}} {\rm d}E \sin^2 \left( \frac{\Delta m^2_{jk} L}{4E} \right) 
    \nonumber
    \\ 
    & \quad \quad \,\,\,\,\,\, + 2 \sum_{j>k} 
    \Im(U^*_{\alpha j} U_{\beta j} U_{\alpha k} U^*_{\beta k})
    \frac{1}{\Delta E}\int^{E_{\rm max}}_{E_{\rm min}} {\rm d}E
    \sin \left( \frac{\Delta m^2_{jk} L}{2E} \right) \\
    & = 
\delta_{\alpha\beta} \nonumber \\ 
    & - 4 \sum_{j>k} 
    \Re(U^*_{\alpha j} U_{\beta j} U_{\alpha k} U^*_{\beta k})
    \frac{1}{\Delta E} 
    \left[ E \sin^2 \left( \frac{\Delta m^2_{jk}L}{4E} \right) - 
    \frac{\Delta m^2_{jk}L}{4} {\rm Si}\left( \frac{\Delta m^2_{jk}L}{2E} \right) \right]^{E=E_{\rm max}}_{E=E_{\rm min}}
    \nonumber
    \\ 
    & + 2 \sum_{j>k} 
    \Im(U^*_{\alpha j} U_{\beta j} U_{\alpha k} U^*_{\beta k}) \frac{1}{\Delta E}
    \left[ E \sin \left( \frac{\Delta m^2_{jk}L}{2E} \right) - \frac{\Delta m^2_{jk}L}{2} {\rm Ci} 
    \left( \frac{\Delta m^2_{jk}L}{2E} \right)
     \right]^{E=E_{\rm max}}_{E=E_{\rm min}} 
     \label{app:neu_osc_exp},
\end{align}
where ${\rm Si}(x)$ is the sine integral and
    ${\rm Ci}(x)$ is the cosine integral.
In the small-$\eta$ or small-$\Delta E$ limit,
    Eq.~\ref{eq:neu_osc_ener_e} recovers the standard
    oscillation formula.
In the large-$\eta$ or large-$\Delta E$ limit,
    we have $E_{\rm max} \rightarrow \infty$ and 
    $E_{\rm min} \rightarrow 0$ such that
    $E_{\rm max}/\Delta E \approx 1$.
Given that ${\rm Si}(x \rightarrow 0) \approx x$,
    ${\rm Si}(x \rightarrow \infty) \approx \pi/2 - (\cos x)/x$,
    ${\rm Ci}(x \rightarrow0) \approx \gamma + \ln(x)$ ($\gamma \approx0.577$ is the Euler's constant), and 
    ${\rm Ci}(x \rightarrow \infty) \approx (\sin x)/x$,
    all the terms in Eq.~\ref{app:neu_osc_exp} except for the Kronecker 
    delta function vanish.
The result is harder to interpret from the equation when $\eta$ is at moderate values, and we take a graphical approach below.

\begin{figure}
    \centering
    \includegraphics[width=0.99\linewidth]{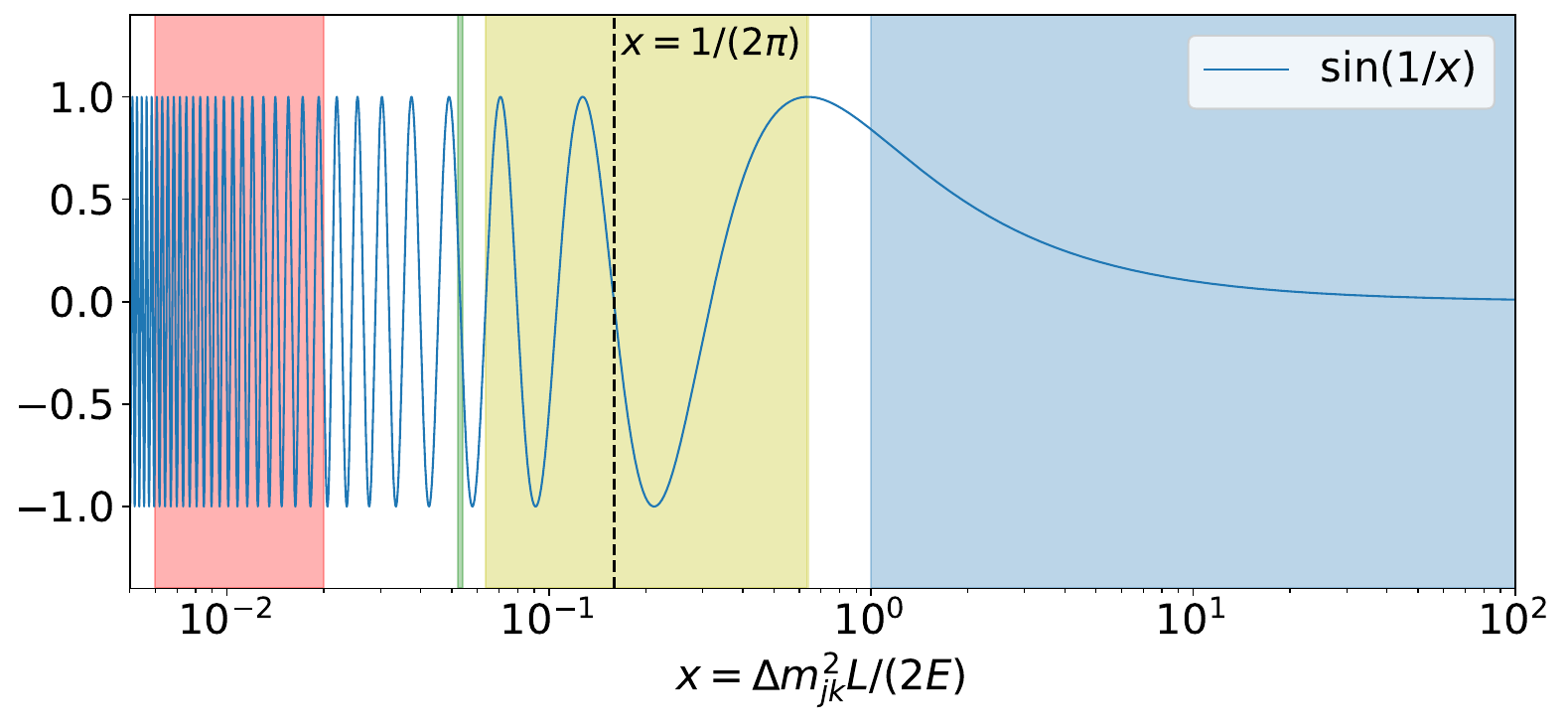}
    \caption{The blue curve shows the $\sin(1/x)$ function. The shaded areas represent different distinct regimes where the integral in Eq.~\ref{eq:neu_osc_ener_e} takes place. 
    The green area represents the small $\eta$ limit,
    the blue area represents the large $\eta$ limit,
    the red area represents the regime where 
    $\eta^{\rm crit}_{jk} < \eta < 1/\eta^{\rm crit}_{jk}$,
    and the yellow area represents the regime where 
    $1/\eta^{\rm crit}_{jk}<\eta<\eta^{\rm crit}_{jk}$.
    These shaded areas correspond to the shaded area in Figure~\ref{app:fig:colored}.}
    \label{app:fig:sin_1_x}
\end{figure}

\begin{figure}
    \centering
    \includegraphics[width=0.49\linewidth]{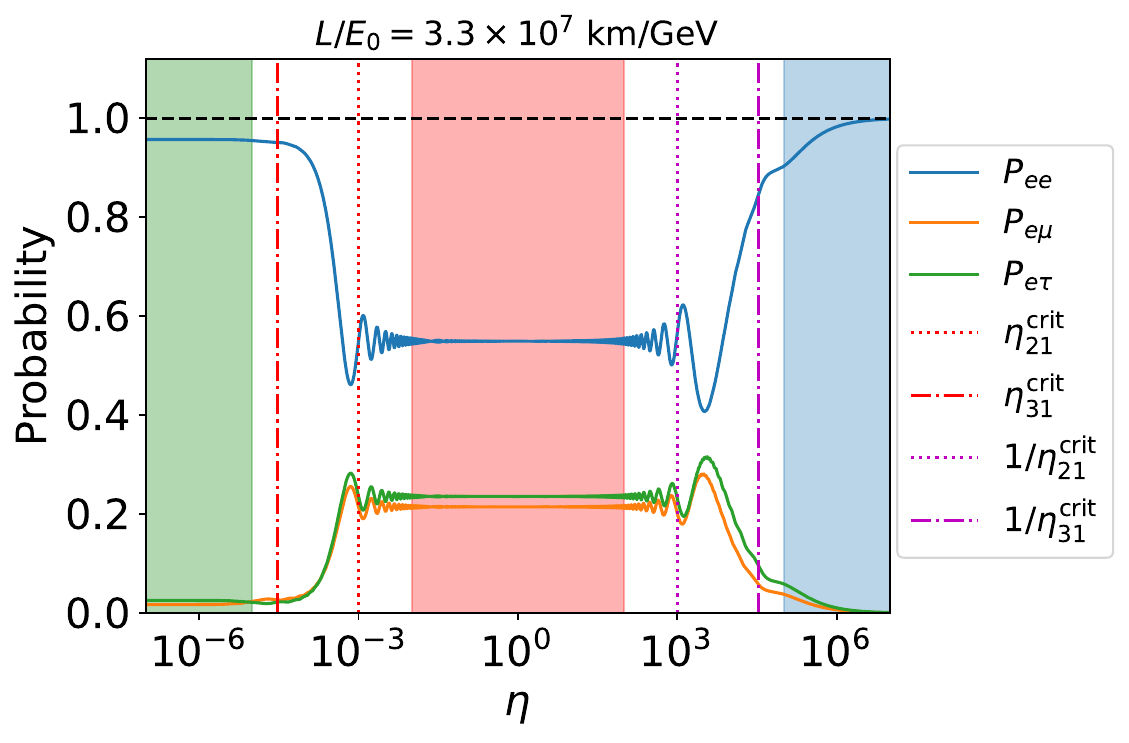}
    \includegraphics[width=0.49\linewidth]{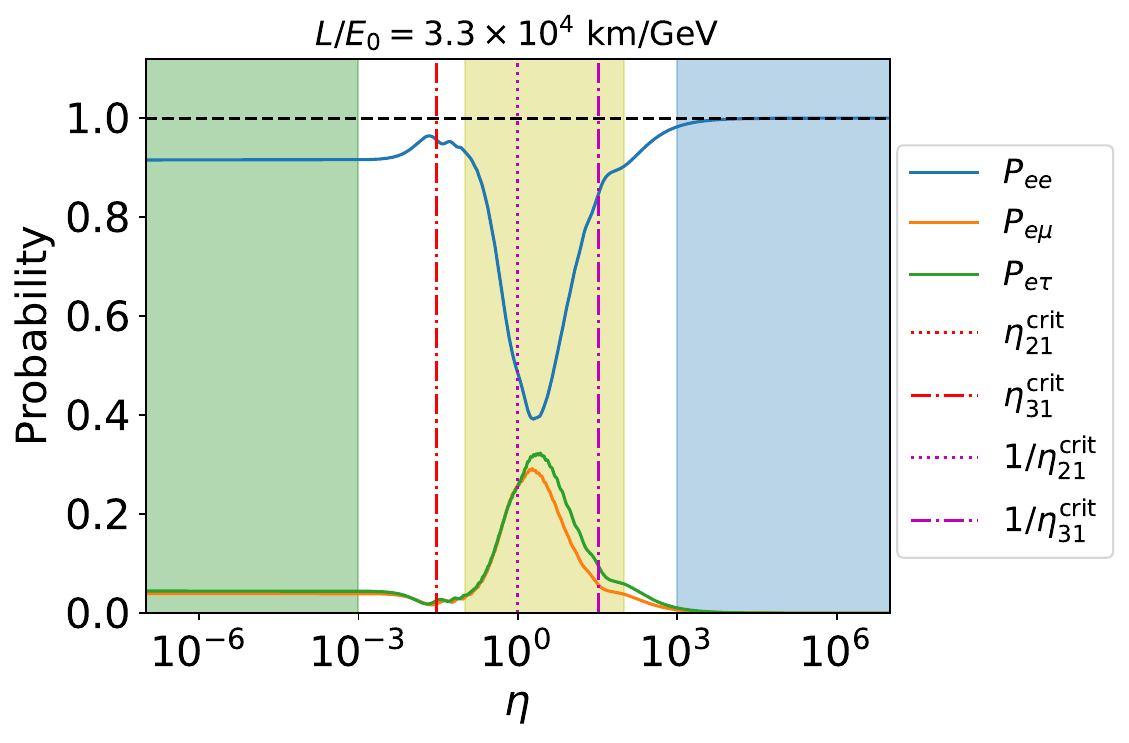}
    \caption{The transition probability when considering the energy resolution of the detector.
    The left and right panels are the same as Figure~\ref{fig:energy}a,d, respectively, 
    except that regions are shaded in different colours.
    The green and blue areas represent the small and large $\eta$ limit, respectively.
    The red and yellow areas represents the regime where 
    $\eta^{\rm crit}_{jk} < \eta < 1/\eta^{\rm crit}_{jk}$
    and 
    $1/\eta^{\rm crit}_{jk}<\eta<\eta^{\rm crit}_{jk}$,
    respectively.
    These shaded areas correspond to the shaded area in Figure~\ref{app:fig:sin_1_x}.}
    \label{app:fig:colored}
\end{figure}

The behaviour of the result depends on the region over which 
the integral of the sine and sine-squared functions 
in Eq.~\ref{eq:neu_osc_ener_e} is evaluated.
This can be understood graphically, 
as illustrated in Figure~\ref{app:fig:sin_1_x},
where the shaded regions represent the distinct regimes 
over which the integral in Eq.~\ref{eq:neu_osc_ener_e} is evaluated.
The green region corresponds to the small-$\eta$ limit.
Since the integration interval is small, 
the integrated value essentially reflects the local value of the integrand.
The blue region corresponds to the large-$\eta$ limit.
Since the integral is dominated by the tail of $\sin(1/x)$, 
whose values approach zero for large $x$, 
the integral also vanishes in this limit.
The red region represents the regime 
$\eta^{\rm crit}_{jk} < \eta < 1/\eta^{\rm crit}_{jk}$,
in which $\sin(1/x)$ behaves similarly to a standard sinusoidal function, 
such that the integral approaches zero for the sine function 
and $1/2$ for the sine-squared function.
The yellow region represents the regime 
$1/\eta^{\rm crit}_{jk}<\eta<\eta^{\rm crit}_{jk}$,
in which part of the integration spans the oscillating regime 
while the remainder falls within the tail of $\sin(1/x)$.
Since these two contributions compete with one another, 
the integral does not converge to a well-defined value.
These shaded regions correspond to those in Figure~\ref{app:fig:colored}, 
which shows the associated transition probability.

\begin{adjustwidth}{-\extralength}{0cm}

\reftitle{References}


\bibliography{references}

@ARTICLE{Kim1996JKPS,
       author = {{Kim}, C.~W.},
        title = "{Neutrino physics: fundamentals of neutrino oscillations.}",
      journal = {Journal of Korean Physical Society},
         year = 1996,
       volume = {29},
        pages = {S157-S166},
          doi = {10.48550/arXiv.hep-ph/9607391},
archivePrefix = {arXiv},
       eprint = {hep-ph/9607391},
 primaryClass = {hep-ph},
       adsurl = {https://ui.adsabs.harvard.edu/abs/1996JKPS...29S.157K}
}

@ARTICLE{Rodrigues2026NewAR,
       author = {{Rodrigues}, Xavier},
        title = "{Neutrinos from extreme astrophysical sources}",
      journal = {\nar},
         year = 2026,
       volume = {102},
          eid = {101747},
        pages = {101747},
          doi = {10.1016/j.newar.2026.101747},
archivePrefix = {arXiv},
       eprint = {2603.10167},
 primaryClass = {astro-ph.HE},
       adsurl = {https://ui.adsabs.harvard.edu/abs/2026NewAR.10201747R}
}

@ARTICLE{Winter2026PhRvD,
       author = {{Winter}, Walter and {Fiorillo}, Damiano F.~G. and {Buson}, Sara},
        title = "{Single-source-class interpretation of the diffuse astrophysical neutrino flux}",
      journal = {\prd},
         year = 2026,
       volume = {113},
       number = {12},
          eid = {123043},
        pages = {123043},
          doi = {10.1103/hgdt-6lk7},
archivePrefix = {arXiv},
       eprint = {2603.15754},
 primaryClass = {astro-ph.HE},
       adsurl = {https://ui.adsabs.harvard.edu/abs/2026PhRvD.113l3043W}
}

@ARTICLE{Fang2022ApJ,
       author = {{Fang}, Ke and {Gallagher}, John S. and {Halzen}, Francis},
        title = "{The TeV Diffuse Cosmic Neutrino Spectrum and the Nature of Astrophysical Neutrino Sources}",
      journal = {\apj},
         year = 2022,
       volume = {933},
       number = {2},
          eid = {190},
        pages = {190},
          doi = {10.3847/1538-4357/ac7649},
archivePrefix = {arXiv},
       eprint = {2205.03740},
 primaryClass = {astro-ph.HE},
       adsurl = {https://ui.adsabs.harvard.edu/abs/2022ApJ...933..190F}
}

@ARTICLE{Oikonomou2019MNRAS,
       author = {{Oikonomou}, Foteini and {Murase}, Kohta and {Padovani}, Paolo and {Resconi}, Elisa and {M{\'e}sz{\'a}ros}, Peter},
        title = "{High-energy neutrino flux from individual blazar flares}",
      journal = {\mnras},
         year = 2019,
       volume = {489},
       number = {3},
        pages = {4347-4366},
          doi = {10.1093/mnras/stz2246},
archivePrefix = {arXiv},
       eprint = {1906.05302},
 primaryClass = {astro-ph.HE},
       adsurl = {https://ui.adsabs.harvard.edu/abs/2019MNRAS.489.4347O}
}

@ARTICLE{Akhmedov2022JHEP,
       author = {{Akhmedov}, Evgeny and {Smirnov}, Alexei Y.},
        title = "{Damping of neutrino oscillations, decoherence and the lengths of neutrino wave packets}",
      journal = {Journal of High Energy Physics},
         year = 2022,
       volume = {2022},
       number = {11},
          eid = {82},
        pages = {82},
          doi = {10.1007/JHEP11(2022)082},
archivePrefix = {arXiv},
       eprint = {2208.03736},
 primaryClass = {hep-ph},
       adsurl = {https://ui.adsabs.harvard.edu/abs/2022JHEP...11..082A}
}

@ARTICLE{Ahlers2018EPJC,
       author = {{Ahlers}, Markus and {Helbing}, Klaus and {P{\'e}rez de los Heros}, Carlos},
        title = "{Probing particle physics with IceCube}",
      journal = {European Physical Journal C},
         year = 2018,
       volume = {78},
       number = {11},
          eid = {924},
        pages = {924},
          doi = {10.1140/epjc/s10052-018-6369-9},
archivePrefix = {arXiv},
       eprint = {1806.05696},
 primaryClass = {astro-ph.HE},
       adsurl = {https://ui.adsabs.harvard.edu/abs/2018EPJC...78..924A}
}

@ARTICLE{Bustamante2015PhRvL,
       author = {{Bustamante}, Mauricio and {Beacom}, John F. and {Winter}, Walter},
        title = "{Theoretically Palatable Flavor Combinations of Astrophysical Neutrinos}",
      journal = {\prl},
         year = 2015,
       volume = {115},
       number = {16},
          eid = {161302},
        pages = {161302},
          doi = {10.1103/PhysRevLett.115.161302},
archivePrefix = {arXiv},
       eprint = {1506.02645},
 primaryClass = {astro-ph.HE},
       adsurl = {https://ui.adsabs.harvard.edu/abs/2015PhRvL.115p1302B}
}

@ARTICLE{Song2021JCAP,
       author = {{Song}, Ningqiang and {Li}, Shirley Weishi and {Arg{\"u}elles}, Carlos A. and {Bustamante}, Mauricio and {Vincent}, Aaron C.},
        title = "{The future of high-energy astrophysical neutrino flavor measurements}",
      journal = {\jcap},
         year = 2021,
       volume = {2021},
       number = {4},
          eid = {054},
        pages = {054},
          doi = {10.1088/1475-7516/2021/04/054},
archivePrefix = {arXiv},
       eprint = {2012.12893},
 primaryClass = {hep-ph},
       adsurl = {https://ui.adsabs.harvard.edu/abs/2021JCAP...04..054S}
}

@ARTICLE{IceCube2026ApJ,
       author = {{Abbasi}, R. and {Ackermann}, M. and {Adams}, J. and {Agarwalla}, S.~K. and {Aguilar}, J.~A. and {Ahlers}, M. and {Alameddine}, J.~M. and {Ali}, S. and {Amin}, N.~M. and {Andeen}, K. and {Arg{\"u}elles}, C. and {Ashida}, Y. and {Athanasiadou}, S. and {Axani}, S.~N. and {Babu}, R. and {Bai}, X. and {Baines-Holmes}, J. and {Balagopal V.}, A. and {Barwick}, S.~W. and {Bash}, S. and {Basu}, V. and {Bay}, R. and {Beatty}, J.~J. and {Becker Tjus}, J. and {Behrens}, P. and {Beise}, J. and {Bellenghi}, C. and {Benkel}, B. and {BenZvi}, S. and {Berley}, D. and {Bernardini}, E. and {Besson}, D.~Z. and {Blaufuss}, E. and {Bloom}, L. and {Blot}, S. and {Bodo}, I. and {Bontempo}, F. and {Book Motzkin}, J.~Y. and {Boscolo Meneguolo}, C. and {B{\"o}ser}, S. and {Botner}, O. and {B{\"o}ttcher}, J. and {Braun}, J. and {Brinson}, B. and {Brisson-Tsavoussis}, Z. and {Burley}, R.~T. and {Butterfield}, D. and {Campana}, M.~A. and {Carloni}, K. and {Carpio}, J. and {Chattopadhyay}, S. and {Chau}, N. and {Chen}, Z. and {Chirkin}, D. and {Choi}, S. and {Clark}, B.~A. and {Coleman}, A. and {Coleman}, P. and {Collin}, G.~H. and {Coloma Borja}, D.~A. and {Connolly}, A. and {Conrad}, J.~M. and {Cowen}, D.~F. and {De Clercq}, C. and {DeLaunay}, J.~J. and {Delgado}, D. and {Delmeulle}, T. and {Deng}, S. and {Desiati}, P. and {de Vries}, K.~D. and {de Wasseige}, G. and {DeYoung}, T. and {D{\'\i}az-V{\'e}lez}, J.~C. and {DiKerby}, S. and {Ding}, T. and {Dittmer}, M. and {Domi}, A. and {Draper}, L. and {Dueser}, L. and {Durnford}, D. and {Dutta}, K. and {DuVernois}, M.~A. and {Ehrhardt}, T. and {Eidenschink}, L. and {Eimer}, A. and {Eller}, P. and {Ellinger}, E. and {Els{\"a}sser}, D. and {Engel}, R. and {Erpenbeck}, H. and {Esmail}, W. and {Eulig}, S. and {Evans}, J. and {Evenson}, P.~A. and {Fan}, K.~L. and {Fang}, K. and {Farrag}, K. and {Fazely}, A.~R. and {Fedynitch}, A. and {Feigl}, N. and {Finley}, C. and {Fischer}, L. and {Fox}, D. and {Franckowiak}, A. and {Fukami}, S. and {F{\"u}rst}, P. and {Gallagher}, J. and {Ganster}, E. and {Garcia}, A. and {Garcia}, M. and {Garg}, G. and {Genton}, E. and {Gerhardt}, L. and {Ghadimi}, A. and {Gl{\"u}senkamp}, T. and {Gonzalez}, J.~G. and {Goswami}, S. and {Granados}, A. and {Grant}, D. and {Gray}, S.~J. and {Griffin}, S. and {Griswold}, S. and {Groth}, K.~M. and {Guevel}, D. and {G{\"u}nther}, C. and {Gutjahr}, P. and {Ha}, C. and {Haack}, C. and {Hallgren}, A. and {Halve}, L. and {Halzen}, F. and {Hamacher}, L. and {Ha Minh}, M. and {Handt}, M. and {Hanson}, K. and {Hardin}, J. and {Harnisch}, A.~A. and {Hatch}, P. and {Haungs}, A. and {H{\"a}ussler}, J. and {Helbing}, K. and {Hellrung}, J. and {Henke}, B. and {Hennig}, L. and {Henningsen}, F. and {Heuermann}, L. and {Hewett}, R. and {Heyer}, N. and {Hickford}, S. and {Hidvegi}, A. and {Hill}, C. and {Hill}, G.~C. and {Hmaid}, R. and {Hoffman}, K.~D. and {Hooper}, D. and {Hori}, S. and {Hoshina}, K. and {Hostert}, M. and {Hou}, W. and {Hrywniak}, M. and {Huber}, T. and {Hultqvist}, K. and {Hymon}, K. and {Ishihara}, A. and {Iwakiri}, W. and {Jacquart}, M. and {Jain}, S. and {Janik}, O. and {Jansson}, M. and {Jeong}, M. and {Jin}, M. and {Kamp}, N. and {Kang}, D. and {Kang}, W. and {Kang}, X. and {Kappes}, A. and {Kardum}, L. and {Karg}, T. and {Karl}, M. and {Karle}, A. and {Katil}, A. and {Kauer}, M. and {Kelley}, J.~L. and {Khanal}, M. and {Khatee Zathul}, A. and {Kheirandish}, A. and {Kimku}, H. and {Kiryluk}, J. and {Klein}, C. and {Klein}, S.~R. and {Kobayashi}, Y. and {Kochocki}, A. and {Koirala}, R. and {Kolanoski}, H. and {Kontrimas}, T. and {K{\"o}pke}, L. and {Kopper}, C. and {Koskinen}, D.~J. and {Koundal}, P. and {Kowalski}, M.},
        title = "{Evidence for Neutrino Emission from X-Ray-bright Active Galactic Nuclei with IceCube}",
      journal = {\apjl},
         year = 2026,
       volume = {1000},
       number = {1},
          eid = {L26},
        pages = {L26},
          doi = {10.3847/2041-8213/ae4aad},
archivePrefix = {arXiv},
       eprint = {2510.13403},
 primaryClass = {astro-ph.HE},
       adsurl = {https://ui.adsabs.harvard.edu/abs/2026ApJ..1000L..26A}
}

@ARTICLE{Akhmedov2012JHEP,
       author = {{Akhmedov}, E.~K. and {Hernandez}, D. and {Smirnov}, A.~Y.},
        title = "{Neutrino production coherence and oscillation experiments}",
      journal = {Journal of High Energy Physics},
         year = 2012,
       volume = {2012},
          eid = {52},
        pages = {52},
          doi = {10.1007/JHEP04(2012)052},
archivePrefix = {arXiv},
       eprint = {1201.4128},
 primaryClass = {hep-ph},
       adsurl = {https://ui.adsabs.harvard.edu/abs/2012JHEP...04..052A}
}

@ARTICLE{Mikheev1986NCimC,
       author = {{Mikheev}, S.~P. and {Smirnov}, A. Iu.},
        title = "{Resonant amplification of {\ensuremath{\nu}} oscillations in matter and solar-neutrino spectroscopy.}",
      journal = {Nuovo Cimento C Geophysics Space Physics C},
         year = 1986,
       volume = {9},
        pages = {17-26},
          doi = {10.1007/BF02508049},
       adsurl = {https://ui.adsabs.harvard.edu/abs/1986NCimC...9...17M}
}

@ARTICLE{Bland-Hawthorn1997Ap&SS,
       author = {{Bland-Hawthorn}, J. and {Gallimore}, J.~F. and {Tacconi}, L.~J. and {Brinks}, E. and {Baum}, S.~A. and {Antonucci}, R.~R.~J. and {Cecil}, G.~N.},
        title = "{The Ringberg Standards for NGC 1068}",
      journal = {\apss},
         year = 1997,
       volume = {248},
       number = {1-2},
        pages = {9-19},
          doi = {10.1023/A:1000567831370},
       adsurl = {https://ui.adsabs.harvard.edu/abs/1997Ap&SS.248....9B}
}

@ARTICLE{Mirizzi2016NCimR,
       author = {{Mirizzi}, A. and {Tamborra}, I. and {Janka}, H.-Th. and {Saviano}, N. and {Scholberg}, K. and {Bollig}, R. and {H{\"u}depohl}, L. and {Chakraborty}, S.},
        title = "{Supernova neutrinos: production, oscillations and detection}",
      journal = {Nuovo Cimento Rivista Serie},
         year = 2016,
       volume = {39},
       number = {1-2},
        pages = {1-112},
          doi = {10.1393/ncr/i2016-10120-8},
archivePrefix = {arXiv},
       eprint = {1508.00785},
 primaryClass = {astro-ph.HE},
       adsurl = {https://ui.adsabs.harvard.edu/abs/2016NCimR..39....1M}
}

@INCOLLECTION{Janka2017book,
       author = {{Janka}, Hans-Thomas},
        title = "{Neutrino Emission from Supernovae}",
    booktitle = {Handbook of Supernovae},
         year = 2017,
       editor = {{Alsabti}, Athem W. and {Murdin}, Paul},
       publisher = {Springer International Publishing AG},
        pages = {1575},
          doi = {10.1007/978-3-319-21846-5_4},
       adsurl = {https://ui.adsabs.harvard.edu/abs/2017hsn..book.1575J}
}

@ARTICLE{Das2026arXiv,
       author = {{Das}, Abhishek and {Murase}, Kohta and {Zhang}, B. Theodore},
        title = "{Multimessenger Constraints on Production Sites of High-Energy Neutrinos from NGC 1068}",
      journal = {arXiv e-prints},
         year = 2026,
          eid = {arXiv:2604.01222},
        pages = {arXiv:2604.01222},
          doi = {10.48550/arXiv.2604.01222},
archivePrefix = {arXiv},
       eprint = {2604.01222},
 primaryClass = {astro-ph.HE},
       adsurl = {https://ui.adsabs.harvard.edu/abs/2026arXiv260401222D}
}

@ARTICLE{Saurenhaus2026PRD,
       author = {{Saurenhaus}, Lena and {Capel}, Francesca and {Oikonomou}, Foteini and {Buchner}, Johannes},
        title = "{Constraining the contribution of Seyfert galaxies to the diffuse neutrino flux in light of point source observations}",
      journal = {\prd},
         year = 2026,
       volume = {113},
       number = {2},
          eid = {023019},
        pages = {023019},
          doi = {10.1103/f66p-k6z9},
archivePrefix = {arXiv},
       eprint = {2507.06110},
 primaryClass = {astro-ph.HE},
       adsurl = {https://ui.adsabs.harvard.edu/abs/2026PhRvD.113b3019S}
}

@ARTICLE{Fiorillo2024ApJ,
       author = {{Fiorillo}, Damiano F.~G. and {Petropoulou}, Maria and {Comisso}, Luca and {Peretti}, Enrico and {Sironi}, Lorenzo},
        title = "{TeV Neutrinos and Hard X-Rays from Relativistic Reconnection in the Corona of NGC 1068}",
      journal = {\apjl},
         year = 2024,
       volume = {961},
       number = {1},
          eid = {L14},
        pages = {L14},
          doi = {10.3847/2041-8213/ad192b},
archivePrefix = {arXiv},
       eprint = {2310.18254},
 primaryClass = {astro-ph.HE},
       adsurl = {https://ui.adsabs.harvard.edu/abs/2024ApJ...961L..14F}
}

@ARTICLE{Fang2023ApJ,
       author = {{Fang}, Ke and {Lopez Rodriguez}, Enrique and {Halzen}, Francis and {Gallagher}, John S.},
        title = "{High-energy Neutrinos from the Inner Circumnuclear Region of NGC 1068}",
      journal = {\apj},
         year = 2023,
       volume = {956},
       number = {1},
          eid = {8},
        pages = {8},
          doi = {10.3847/1538-4357/acee70},
archivePrefix = {arXiv},
       eprint = {2307.07121},
 primaryClass = {astro-ph.HE},
       adsurl = {https://ui.adsabs.harvard.edu/abs/2023ApJ...956....8F}
}

@ARTICLE{HyperK2018arXiv,
       author = {{Hyper-Kamiokande Proto-Collaboration} and {Abe}, K. and {Abe}, Ke. and {Aihara}, H. and {Aimi}, A. and {Akutsu}, R. and {Andreopoulos}, C. and {Anghel}, I. and {Anthony}, L.~H.~V. and et al.},
        title = "{Hyper-Kamiokande Design Report}",
      journal = {arXiv e-prints},
         year = 2018,
          eid = {arXiv:1805.04163},
        pages = {arXiv:1805.04163},
          doi = {10.48550/arXiv.1805.04163},
archivePrefix = {arXiv},
       eprint = {1805.04163},
 primaryClass = {physics.ins-det},
       adsurl = {https://ui.adsabs.harvard.edu/abs/2018arXiv180504163H}
}

@article{SuperK2021PRD,
  title = {Diffuse supernova neutrino background search at Super-Kamiokande},
  author = {Abe, K. and Bronner, C. and Hayato, Y. and Hiraide, K. and Ikeda, M. and Imaizumi, S. and Kameda, J. and Kanemura, Y. and Kataoka, Y. and Miki, S. and Miura, M. and Moriyama, S. and Nagao, Y. and Nakahata, M. and Nakayama, S. and Okada, T. and Okamoto, K. and Orii, A. and Pronost, G. and Sekiya, H. and Shiozawa, M. and Sonoda, Y. and Suzuki, Y. and Takeda, A. and Takemoto, Y. and Takenaka, A. and Tanaka, H. and Watanabe, S. and Yano, T. and Han, S. and Kajita, T. and Okumura, K. and Tashiro, T. and Xia, J. and Megias, G. D. and Bravo-Bergu\~no, D. and Labarga, L. and Marti, Ll. and Zaldivar, B. and Pointon, B. W. and Blaszczyk, F. d. M. and Kearns, E. and Raaf, J. L. and Stone, J. L. and Wan, L. and Wester, T. and Bian, J. and Griskevich, N. J. and Kropp, W. R. and Locke, S. and Mine, S. and Smy, M. B. and Sobel, H. W. and Takhistov, V. and Hill, J. and Kim, J. Y. and Lim, I. T. and Park, R. G. and Bodur, B. and Scholberg, K. and Walter, C. W. and Cao, S. and Bernard, L. and Coffani, A. and Drapier, O. and El Hedri, S. and Giampaolo, A. and Gonin, M. and Mueller, Th. A. and Paganini, P. and Quilain, B. and Ishizuka, T. and Nakamura, T. and Jang, J. S. and Learned, J. G. and Anthony, L. H. V. and Martin, D. and Scott, M. and Sztuc, A. A. and Uchida, Y. and Berardi, V. and Catanesi, M. G. and Radicioni, E. and Calabria, N. F. and Machado, L. N. and De Rosa, G. and Collazuol, G. and Iacob, F. and Lamoureux, M. and Mattiazzi, M. and Ospina, N. and Ludovici, L. and Maekawa, Y. and Nishimura, Y. and Friend, M. and Hasegawa, T. and Ishida, T. and Kobayashi, T. and Jakkapu, M. and Matsubara, T. and Nakadaira, T. and Nakamura, K. and Oyama, Y. and Sakashita, K. and Sekiguchi, T. and Tsukamoto, T. and Kotsar, Y. and Nakano, Y. and Ozaki, H. and Shiozawa, T. and Suzuki, A. T. and Takeuchi, Y. and Yamamoto, S. and Ali, A. and Ashida, Y. and Feng, J. and Hirota, S. and Kikawa, T. and Mori, M. and Nakaya, T. and Wendell, R. A. and Yasutome, K. and Fernandez, P. and McCauley, N. and Mehta, P. and Tsui, K. M. and Fukuda, Y. and Itow, Y. and Menjo, H. and Niwa, T. and Sato, K. and Tsukada, M. and Lagoda, J. and Lakshmi, S. M. and Mijakowski, P. and Zalipska, J. and Jiang, J. and Jung, C. K. and Vilela, C. and Wilking, M. J. and Yanagisawa, C. and Hagiwara, K. and Harada, M. and Horai, T. and Ishino, H. and Ito, S. and Kitagawa, H. and Koshio, Y. and Ma, W. and Piplani, N. and Sakai, S. and Barr, G. and Barrow, D. and Cook, L. and Goldsack, A. and Samani, S. and Wark, D. and Nova, F. and Boschi, T. and Di Lodovico, F. and Gao, J. and Migenda, J. and Taani, M. and Zsoldos, S. and Yang, J. Y. and Jenkins, S. J. and Malek, M. and McElwee, J. M. and Stone, O. and Thiesse, M. D. and Thompson, L. F. and Okazawa, H. and Kim, S. B. and Seo, J. W. and Yu, I. and Nishijima, K. and Koshiba, M. and Iwamoto, K. and Nakagiri, K. and Nakajima, Y. and Ogawa, N. and Yokoyama, M. and Martens, K. and Vagins, M. R. and Kuze, M. and Izumiyama, S. and Yoshida, T. and Inomoto, M. and Ishitsuka, M. and Ito, H. and Kinoshita, T. and Matsumoto, R. and Ohta, K. and Shinoki, M. and Suganuma, T. and Ichikawa, A. K. and Nakamura, K. and Martin, J. F. and Tanaka, H. A. and Towstego, T. and Akutsu, R. and Gousy-Leblanc, V. and Hartz, M. and Konaka, A. and de Perio, P. and Prouse, N. W. and Chen, S. and Xu, B. D. and Zhang, Y. and Posiadala-Zezula, M. and Hadley, D. and O'Flaherty, M. and Richards, B. and Jamieson, B. and Walker, J. and Minamino, A. and Okamoto, K. and Pintaudi, G. and Sano, S. and Sasaki, R.},
  collaboration = {Super-Kamiokande Collaboration},
  journal = {Phys. Rev. D},
  volume = {104},
  issue = {12},
  pages = {122002},
  numpages = {41},
  year = {2021},
  publisher = {American Physical Society},
  doi = {10.1103/PhysRevD.104.122002},
  url = {https://link.aps.org/doi/10.1103/PhysRevD.104.122002}
}

@ARTICLE{Anada1990PRD,
       author = {{Anada}, Hajime and {Nishimura}, Haruhiko},
        title = "{Coherence condition for resonant neutrino oscillation}",
      journal = {\prd},
         year = 1990,
       volume = {41},
       number = {8},
        pages = {2379-2383},
          doi = {10.1103/PhysRevD.41.2379},
       adsurl = {https://ui.adsabs.harvard.edu/abs/1990PhRvD..41.2379A}
}

@ARTICLE{Anada1988PRD,
       author = {{Anada}, H. and {Nishimura}, H.},
        title = "{Neutrino vacuum oscillation and neutrino burst from SN1987A}",
      journal = {\prd},
         year = 1988,
       volume = {37},
       number = {2},
        pages = {552-554},
          doi = {10.1103/PhysRevD.37.552},
       adsurl = {https://ui.adsabs.harvard.edu/abs/1988PhRvD..37..552A}
}

@ARTICLE{Kersten2016EPJC,
       author = {{Kersten}, J{\"o}rn and {Smirnov}, Alexei Yu.},
        title = "{Decoherence and oscillations of supernova neutrinos}",
      journal = {European Physical Journal C},
         year = 2016,
       volume = {76},
       number = {6},
          eid = {339},
        pages = {339},
          doi = {10.1140/epjc/s10052-016-4187-5},
archivePrefix = {arXiv},
       eprint = {1512.09068},
 primaryClass = {hep-ph},
       adsurl = {https://ui.adsabs.harvard.edu/abs/2016EPJC...76..339K}
}

@ARTICLE{Coleman2024PRD,
       author = {{Coleman}, Alan and {Ericsson}, Oscar and {Glaser}, Christian and {Bustamante}, Mauricio},
        title = "{Flavor composition of ultrahigh-energy cosmic neutrinos: Measurement forecasts for in-ice radio-based EeV neutrino telescopes}",
      journal = {\prd},
         year = 2024,
       volume = {110},
       number = {2},
          eid = {023044},
        pages = {023044},
          doi = {10.1103/PhysRevD.110.023044},
archivePrefix = {arXiv},
       eprint = {2402.02432},
 primaryClass = {astro-ph.HE},
       adsurl = {https://ui.adsabs.harvard.edu/abs/2024PhRvD.110b3044C}
}

@ARTICLE{Riabtsev2023PLB,
       author = {{Riabtsev}, Kirill and {Troitsky}, Sergey},
        title = "{Energy-dependent flavor ratios, cascade/track spectrum tension and high-energy neutrinos from magnetospheres of supermassive black holes}",
      journal = {Physics Letters B},
         year = 2023,
       volume = {839},
          eid = {137758},
        pages = {137758},
          doi = {10.1016/j.physletb.2023.137758},
archivePrefix = {arXiv},
       eprint = {2204.09339},
 primaryClass = {astro-ph.HE},
       adsurl = {https://ui.adsabs.harvard.edu/abs/2023PhLB..83937758R}
}

@ARTICLE{Baerwald2011PRD,
       author = {{Baerwald}, Philipp and {H{\"u}mmer}, Svenja and {Winter}, Walter},
        title = "{Magnetic field and flavor effects on the gamma-ray burst neutrino flux}",
      journal = {\prd},
         year = 2011,
       volume = {83},
       number = {6},
          eid = {067303},
        pages = {067303},
          doi = {10.1103/PhysRevD.83.067303},
archivePrefix = {arXiv},
       eprint = {1009.4010},
 primaryClass = {astro-ph.HE},
       adsurl = {https://ui.adsabs.harvard.edu/abs/2011PhRvD..83f7303B}
}

@article{SuperK2024PRD,
  title = {Solar neutrino measurements using the full data period of Super-Kamiokande-IV},
  author = {Abe, K. and Bronner, C. and Hayato, Y. and Hiraide, K. and Hosokawa, K. and Ieki, K. and Ikeda, M. and Imaizumi, S. and Iyogi, K. and Kameda, J. and Kanemura, Y. and Kaneshima, R. and Kashiwagi, Y. and Kataoka, Y. and Kato, Y. and Kishimoto, Y. and Miki, S. and Mine, S. and Miura, M. and Mochizuki, T. and Moriyama, S. and Nagao, Y. and Nakahata, M. and Nakano, Y. and Nakayama, S. and Noguchi, Y. and Okada, T. and Okamoto, K. and Orii, A. and Sato, K. and Sekiya, H. and Shiba, H. and Shimizu, K. and Shiozawa, M. and Sonoda, Y. and Suzuki, Y. and Takeda, A. and Takemoto, Y. and Takenaka, A. and Tanaka, H. and Watanabe, S. and Yano, T. and Han, S. and Kajita, T. and Okumura, K. and Tashiro, T. and Tomiya, T. and Wang, R. and Wang, X. and Yoshida, S. and Bravo-Bergu\~no, D. and Fernandez, P. and Labarga, L. and Ospina, N. and Zaldivar, B. and Pointon, B. W. and Blaszczyk, F. d. M. and Kachulis, C. and Kearns, E. and Raaf, J. L. and Stone, J. L. and Wan, L. and Wester, T. and Bian, J. and Griskevich, N. J. and Kropp, W. R. and Locke, S. and Smy, M. B. and Sobel, H. W. and Takhistov, V. and Weatherly, P. and Yankelevich, A. and Ganezer, K. S. and Hill, J. and Jang, M. C. and Kim, J. Y. and Lee, S. and Lim, I. T. and Moon, D. H. and Park, R. G. and Bodur, B. and Scholberg, K. and Walter, C. W. and Beauch\^ene, A. and Bernard, L. and Coffani, A. and Drapier, O. and El Hedri, S. and Giampaolo, A. and Imber, J. and Mueller, Th. A. and Paganini, P. and Rogly, R. and Quilain, B. and Santos, A. and Nakamura, T. and Jang, J. S. and Machado, L. N. and Learned, J. G. and Matsuno, S. and Iovine, N. and Choi, K. and Cao, S. and Anthony, L. H. V. and Litchfield, R. P. and Prouse, N. and Marin, D. and Scott, M. and Sztuc, A. A. and Uchida, Y. and Berardi, V. and Catanesi, M. G. and Intonti, R. A. and Radicioni, E. and Calabria, N. F. and De Rosa, G. and Langella, A. and Collazuol, G. and Iacob, F. and Lamoureux, M. and Mattiazzi, M. and Ludovici, L. and Gonin, M. and P\'eriss\'e, L. and Pronost, G. and Fujisawa, C. and Maekawa, Y. and Nishimura, Y. and Okazaki, R. and Friend, M. and Hasegawa, T. and Ishida, T. and Jakkapu, M. and Kobayashi, T. and Matsubara, T. and Nakadaira, T. and Nakamura, K. and Oyama, Y. and Sakashita, K. and Sekiguchi, T. and Tsukamoto, T. and Boschi, T. and Bhuiyan, N. and Burton, G. T. and Gao, J. and Goldsack, A. and Katori, T. and Di Lodovico, F. and Migenda, J. and Molina Sedgwick, S. and Ramsden, R. M. and Taani, M. and Xie, Z. and Zsoldos, S. and Abe, KE. and Hasegawa, M. and Isobe, Y. and Kotsar, Y. and Miyabe, H. and Ozaki, H. and Shiozawa, T. and Sugimoto, T. and Suzuki, A. T. and Takagi, Y. and Takeuchi, Y. and Yamamoto, S. and Zhong, H. and Ashida, Y. and Feng, J. and Feng, L. and Hayashino, T. and Hirota, S. and Hu, J. R. and Hu, Z. and Jiang, M. and Kawaue, M. and Kikawa, T. and Mori, M. and Nakamura, KE. and Nakaya, T. and Wendell, R. A. and Yasutome, K. and Jenkins, S. J. and McCauley, N. and Mehta, P. and Pritchard, A. and Tarrant, A. and Wilking, M. J. and Fukuda, Y. and Itow, Y. and Menjo, H. and Murase, M. and Ninomiya, K. and Niwa, T. and Tsukada, M. and Yoshioka, Y. and Frankiewicz, K. and Lagoda, J. and Mandal, M. and Mijakowski, P. and Prabhu, Y. S. and Zalipska, J. and Jiang, J. and Jia, M. and Jung, C. K. and Palomino, J. L. and Santucci, G. and Shi, W. and Vilela, C. and Yanagisawa, C. and Fukuda, D. and Hagiwara, K. and Harada, M. and Hino, Y. and Horai, T. and Ishino, H. and Ito, S. and Kitagawa, H. and Koshio, Y. and Ma, W. and Nakanishi, F. and Piplani, N. and Sakai, S. and Sakuda, M. and Tada, T. and Tano, T. and Xu, C. and Yamaguchi, R. and Ishizuka, T. and Kuno, Y. and Barr, G. and Barrow, D. and Cook, L. and Samani, S. and Simpson, C. and Wark, D. and Holin, A. M. and Nova, F. and Jung, S. and Yang, B. and Yang, J. Y. and Yoo, J. and Fannon, J. E. P. and Kneale, L. and Malek, M. and McElwee, J. M. and Stone, O. and Thiesse, M. D. and Thompson, L. F. and Wilson, S. T. and Okazawa, H. and Lakshmi, S. M. and Choi, Y. and Kim, S. B. and Kwon, E. and Seo, J. W. and Yu, I. and Ichikawa, A. K. and Nakamura, K. and Tairafune, S. and Nishijima, K. and Eguchi, A. and Iwamoto, K. and Nakagiri, K. and Nakajima, Y. and Ogawa, N. and Shima, S. and Watanabe, E. and Yokoyama, M. and Calland, R. G. and Fujita, S. and Jes\'us-Valls, C. and Xia, J. and Ming, T. K. and de Perio, P. and Martens, K. and Murdoch, M. and Vagins, M. R. and Izumiyama, S. and Kuze, M. and Matsumoto, R. and Okajima, Y. and Tanaka, M. and Yoshida, T. and Inomoto, M. and Ishitsuka, M. and Ito, H. and Kinoshita, T. and Matsumoto, R. and Ohta, K. and Ommura, Y. and Shinoki, M. and Shigeta, N. and Suganuma, T. and Yamauchi, K. and Yoshida, T. and Martin, J. F. and Nantais, C. M. and Tanaka, H. A. and Towstego, T. and Gaur, R. and Gousy-Leblanc, V. and Hartz, M. and Konaka, A. and Li, X. and Chen, S. and Xu, B. D. and Zhang, B. and Berkman, S. and Posiadala-Zezula, M. and Boyd, S. B. and Edwards, R. and Hadley, D. and Nicholson, M. and O'Flaherty, M. and Richards, B. and Ali, A. and Jamieson, B. and Walker, J. and Amanai, S. and Marti, Ll. and Minamino, A. and Okamoto, K. and Pintaudi, G. and Sano, S. and Sasaki, R. and Suzuki, S. and Wada, K.},
  collaboration = {Super-Kamiokande Collaboration},
  journal = {Phys. Rev. D},
  volume = {109},
  issue = {9},
  pages = {092001},
  numpages = {44},
  year = {2024},
  publisher = {American Physical Society},
  doi = {10.1103/PhysRevD.109.092001},
  url = {https://link.aps.org/doi/10.1103/PhysRevD.109.092001}
}

@article{SNO2024PRD,
  title = {Measurement of the $^{8}\mathrm{B}$ solar neutrino flux using the full $\mathrm{SNO}+$ water phase dataset},
  author = {Allega, A. and Anderson, M. R. and Andringa, S. and Askins, M. and Asner, D. M. and Auty, D. J. and Bacon, A. and Bar\~ao, F. and Barros, N. and Bayes, R. and Beier, E. W. and Bialek, A. and Biller, S. D. and Blucher, E. and Caden, E. and Callaghan, E. J. and Chen, M. and Cheng, S. and Cleveland, B. and Cookman, D. and Corning, J. and Cox, M. A. and Dehghani, R. and Deloye, J. and Depatie, M. M. and Di Lodovico, F. and Dima, C. and Dittmer, J. and Dixon, K. H. and Esmaeilian, M. S. and Falk, E. and Fatemighomi, N. and Ford, R. and Gaur, A. and Gonz\'alez-Reina, O. I. and Gooding, D. and Grant, C. and Grove, J. and Hall, S. and Hallin, A. L. and Hallman, D. and Heintzelman, W. J. and Helmer, R. L. and Hewitt, C. and Hreljac, B. and Hu, J. and Huang, P. and Hunt-Stokes, R. and Hussain, S. M. A. and In\'acio, A. S. and Jillings, C. J. and Kaluzienski, S. and Kaptanoglu, T. and Kladnik, J. and Klein, J. R. and Kormos, L. L. and Krar, B. and Kraus, C. and Krauss, C. B. and Kroupov\'a, T. and Lake, C. and Lebanowski, L. and Lefebvre, C. and Lozza, V. and Luo, M. and Maio, A. and Manecki, S. and Maneira, J. and Martin, R. D. and McCauley, N. and McDonald, A. B. and Milton, G. and Morris, D. and Mubasher, M. and Naugle, S. and Nolan, L. J. and O'Keeffe, H. M. and Orebi Gann, G. D. and Page, J. and Paleshi, K. and Parker, W. and Paton, J. and Peeters, S. J. M. and Pickard, L. and Quenallata, B. and Ravi, P. and Reichold, A. and Riccetto, S. and Rose, J. and Rosero, R. and Semenec, I. and Simms, J. and Skensved, P. and Smiley, M. and Svoboda, R. and Tam, B. and Tseng, J. and V\'azquez-J\'auregui, E. and Virtue, C. J. and Ward, M. and Wilson, J. R. and Wilson, J. D. and Wright, A. and Yang, S. and Yeh, M. and Ye, Z. and Yu, S. and Zhang, Y. and Zuber, K. and Zummo, A.},
  collaboration = {$\mathrm{SNO}+$ Collaboration},
  journal = {Phys. Rev. D},
  volume = {110},
  issue = {12},
  pages = {122003},
  numpages = {9},
  year = {2024},
  publisher = {American Physical Society},
  doi = {10.1103/PhysRevD.110.122003},
  url = {https://link.aps.org/doi/10.1103/PhysRevD.110.122003}
}

@ARTICLE{Esteban2024JHEP,
       author = {{Esteban}, Ivan and {Gonzalez-Garcia}, M.~C. and {Maltoni}, Michele and {Martinez-Soler}, Ivan and {Pinheiro}, Jo{\~a}o Paulo and {Schwetz}, Thomas},
        title = "{NuFit-6.0: updated global analysis of three-flavor neutrino oscillations}",
      journal = {Journal of High Energy Physics},
         year = 2024,
       volume = {2024},
       number = {12},
          eid = {216},
        pages = {216},
          doi = {10.1007/JHEP12(2024)216},
archivePrefix = {arXiv},
       eprint = {2410.05380},
 primaryClass = {hep-ph},
       adsurl = {https://ui.adsabs.harvard.edu/abs/2024JHEP...12..216E}
}

@article{T2K2025,
  author = {{The NOvA Collaboration} and {The T2K Collaboration}},
  title = {{Joint neutrino oscillation analysis from the T2K and NOvA experiments}},
  journal = {\nat},
  year = {2025},
  volume = {646},
  pages = {818-824},
  doi = {10.1038/s41586-025-09599-3}
}

@article{Smolsky2025Natur,
  author = {{Smolsky}, Joseph and {Leach}, Kyle G. and {Abells}, Ryan and {Amaro}, Pedro and {Andoche}, Adrien and {Borbridge}, Keith and {Bray}, Connor and {Cantor}, Robin and {Diercks}, David and {Fretwell}, Spencer and et al.},
  title = {{Direct experimental constraints on the spatial extent of a neutrino wavepacket}},
  journal = {\nat},
  year = {2025},
  volume = {638},
  number = {8051},
  pages = {640-644},
  doi = {10.1038/s41586-024-08479-6},
  archiveprefix = {arXiv},
  eprint = {2404.03102},
  primaryclass = {nucl-ex},
  adsurl = {https://ui.adsabs.harvard.edu/abs/2025Natur.638..640S},
}

@article{IceCube23Sci,
  author = {{IceCube Collaboration} and R. Abbasi  and M. Ackermann  and J. Adams  and J. A. Aguilar  and M. Ahlers  and M. Ahrens  and J. M. Alameddine  and A. A. Alves  and N. M. Amin  and K. Andeen  and T. Anderson  and G. Anton  and C. Argüelles  and Y. Ashida  and S. Athanasiadou  and S. Axani  and X. Bai  and A. Balagopal V.  and S. W. Barwick  and V. Basu  and S. Baur  and R. Bay  and J. J. Beatty  and K.-H. Becker  and J. Becker Tjus  and J. Beise  and C. Bellenghi  and S. Benda  and S. BenZvi  and D. Berley  and E. Bernardini  and D. Z. Besson  and G. Binder  and D. Bindig  and E. Blaufuss  and S. Blot  and M. Boddenberg  and F. Bontempo  and J. Y. Book  and J. Borowka  and S. Böser  and O. Botner  and J. Böttcher  and E. Bourbeau  and F. Bradascio  and J. Braun  and B. Brinson  and S. Bron  and J. Brostean-Kaiser  and R. T. Burley  and R. S. Busse  and M. A. Campana  and E. G. Carnie-Bronca  and C. Chen  and Z. Chen  and D. Chirkin  and K. Choi  and B. A. Clark  and K. Clark  and L. Classen  and A. Coleman  and G. H. Collin  and A. Connolly  and J. M. Conrad  and P. Coppin  and P. Correa  and D. F. Cowen  and R. Cross  and C. Dappen  and P. Dave  and C. De Clercq  and J. J. DeLaunay  and D. Delgado López  and H. Dembinski  and K. Deoskar  and A. Desai  and P. Desiati  and K. D. de Vries  and G. de Wasseige  and T. DeYoung  and A. Diaz  and J. C. Díaz-Vélez  and M. Dittmer  and H. Dujmovic  and M. Dunkman  and M. A. DuVernois  and T. Ehrhardt  and P. Eller  and R. Engel  and H. Erpenbeck  and J. Evans  and P. A. Evenson  and K. L. Fan  and A. R. Fazely  and A. Fedynitch  and N. Feigl  and S. Fiedlschuster  and A. T. Fienberg  and C. Finley  and L. Fischer  and D. Fox  and A. Franckowiak  and E. Friedman  and A. Fritz  and P. Fürst  and T. K. Gaisser  and J. Gallagher  and E. Ganster  and A. Garcia  and S. Garrappa  and L. Gerhardt  and A. Ghadimi  and C. Glaser  and T. Glauch  and T. Glüsenkamp  and N. Goehlke  and A. Goldschmidt  and J. G. Gonzalez  and S. Goswami  and D. Grant  and T. Grégoire  and S. Griswold  and C. Günther  and P. Gutjahr  and C. Haack  and A. Hallgren  and R. Halliday  and L. Halve  and F. Halzen  and M. Ha Minh  and K. Hanson  and J. Hardin  and A. A. Harnisch  and A. Haungs  and K. Helbing  and F. Henningsen  and E. C. Hettinger  and S. Hickford  and J. Hignight  and C. Hill  and G. C. Hill  and K. D. Hoffman  and K. Hoshina  and W. Hou  and F. Huang  and M. Huber  and T. Huber  and K. Hultqvist  and M. Hünnefeld  and R. Hussain  and K. Hymon  and S. In  and N. Iovine  and A. Ishihara  and M. Jansson  and G. S. Japaridze  and M. Jeong  and M. Jin  and B. J. P. Jones  and D. Kang  and W. Kang  and X. Kang  and A. Kappes  and D. Kappesser  and L. Kardum  and T. Karg  and M. Karl  and A. Karle  and U. Katz  and M. Kauer  and M. Kellermann  and J. L. Kelley  and A. Kheirandish  and K. Kin  and J. Kiryluk  and S. R. Klein  and A. Kochocki  and R. Koirala  and H. Kolanoski  and T. Kontrimas  and L. Köpke  and C. Kopper  and S. Kopper  and D. J. Koskinen  and P. Koundal  and M. Kovacevich  and M. Kowalski  and T. Kozynets  and E. Krupczak  and E. Kun  and N. Kurahashi  and N. Lad  and C. Lagunas Gualda  and J. L. Lanfranchi  and M. J. Larson  and F. Lauber  and J. P. Lazar  and J. W. Lee  and K. Leonard  and A. Leszczyńska  and Y. Li  and M. Lincetto  and Q. R. Liu  and M. Liubarska  and E. Lohfink  and C. J. Lozano Mariscal  and L. Lu  and F. Lucarelli  and A. Ludwig  and W. Luszczak  and Y. Lyu  and W. Y. Ma  and J. Madsen  and K. B. M. Mahn  and Y. Makino  and S. Mancina  and I. C. Mariş  and I. Martinez-Soler  and R. Maruyama  and S. McCarthy  and T. McElroy  and F. McNally  and J. V. Mead  and K. Meagher  and S. Mechbal  and A. Medina  and M. Meier  and S. Meighen-Berger  and Y. Merckx  and J. Micallef  and D. Mockler  and T. Montaruli  and R. W. Moore  and K. Morik  and R. Morse  and M. Moulai  and T. Mukherjee  and R. Naab  and R. Nagai  and R. Nahnhauer  and U. Naumann  and J. Necker  and L. V. Nguyen  and H. Niederhausen  and M. U. Nisa  and S. C. Nowicki  and D. Nygren  and A. Obertacke Pollmann  and M. Oehler  and B. Oeyen  and A. Olivas  and E. O'Sullivan  and H. Pandya  and D. V. Pankova  and N. Park  and G. K. Parker  and E. N. Paudel  and L. Paul  and C. Pérez de los Heros  and L. Peters  and J. Peterson  and S. Philippen  and S. Pieper  and A. Pizzuto  and M. Plum  and Y. Popovych  and A. Porcelli  and M. Prado Rodriguez  and B. Pries  and G. T. Przybylski  and C. Raab  and J. Rack-Helleis  and A. Raissi  and M. Rameez  and K. Rawlins  and I. C. Rea  and Z. Rechav  and A. Rehman  and P. Reichherzer  and R. Reimann  and G. Renzi  and E. Resconi  and S. Reusch  and W. Rhode  and M. Richman  and B. Riedel  and E. J. Roberts  and S. Robertson  and G. Roellinghoff  and M. Rongen  and C. Rott  and T. Ruhe  and D. Ryckbosch  and D. Rysewyk Cantu  and I. Safa  and J. Saffer  and D. Salazar-Gallegos  and P. Sampathkumar  and S. E. Sanchez Herrera  and A. Sandrock  and M. Santander  and S. Sarkar  and S. Sarkar  and K. Satalecka  and M. Schaufel  and H. Schieler  and S. Schindler  and T. Schmidt  and A. Schneider  and J. Schneider  and F. G. Schröder  and L. Schumacher  and G. Schwefer  and S. Sclafani  and D. Seckel  and S. Seunarine  and A. Sharma  and S. Shefali  and N. Shimizu  and M. Silva  and B. Skrzypek  and B. Smithers  and R. Snihur  and J. Soedingrekso  and A. Sogaard  and D. Soldin  and C. Spannfellner  and G. M. Spiczak  and C. Spiering  and M. Stamatikos  and T. Stanev  and R. Stein  and J. Stettner  and T. Stezelberger  and B. Stokstad  and T. Stürwald  and T. Stuttard  and G. W. Sullivan  and I. Taboada  and S. Ter-Antonyan  and J. Thwaites  and S. Tilav  and F. Tischbein  and K. Tollefson  and C. Tönnis  and S. Toscano  and D. Tosi  and A. Trettin  and M. Tselengidou  and C. F. Tung  and A. Turcati  and R. Turcotte  and C. F. Turley  and J. P. Twagirayezu  and B. Ty  and M. A. Unland Elorrieta  and N. Valtonen-Mattila  and J. Vandenbroucke  and N. van Eijndhoven  and D. Vannerom  and J. van Santen  and J. Veitch-Michaelis  and S. Verpoest  and C. Walck  and W. Wang  and T. B. Watson  and C. Weaver  and P. Weigel  and A. Weindl  and M. J. Weiss  and J. Weldert  and C. Wendt  and J. Werthebach  and M. Weyrauch  and N. Whitehorn  and C. H. Wiebusch  and N. Willey  and D. R. Williams  and M. Wolf  and G. Wrede  and J. Wulff  and X. W. Xu  and J. P. Yanez  and E. Yildizci  and S. Yoshida  and S. Yu  and T. Yuan  and Z. Zhang  and P. Zhelnin },
  title = {Observation of high-energy neutrinos from the Galactic plane},
  journal = {Science},
  volume = {380},
  number = {6652},
  pages = {1338-1343},
  year = {2023},
  doi = {10.1126/science.adc9818},
  url = {https://www.science.org/doi/abs/10.1126/science.adc9818},
  eprint = {},
}

@article{IceCube22Sci,
  author = {{IceCube Collaboration} and {Abbasi}, R. and {Ackermann}, M. and {Adams}, J. and {Aguilar}, J.~A. and {Ahlers}, M. and {Ahrens}, M. and {Alameddine}, J.~M. and {Alispach}, C. and {Alves}, A.~A., Jr. and {Amin}, N.~M. and {Andeen}, K. and {Anderson}, T. and {Anton}, G. and {Arg{\"u}elles}, C. and {Ashida}, Y. and {Axani}, S. and {Bai}, X. and {Balagopal}, A.~V. and {Barbano}, V.~A. and {Barwick}, S.~W. and {Bastian}, B. and {Basu}, V. and {Baur}, S. and {Bay}, R. and {Beatty}, J.~J. and {Becker}, K. -H. and {Becker Tjus}, J. and {Bellenghi}, C. and {Benzvi}, S. and {Berley}, D. and {Bernardini}, E. and {Besson}, D.~Z. and {Binder}, G. and {Bindig}, D. and {Blaufuss}, E. and {Blot}, S. and {Boddenberg}, M. and {Bontempo}, F. and {Borowka}, J. and {B{\"o}ser}, S. and {Botner}, O. and {B{\"o}ttcher}, J. and {Bourbeau}, E. and {Bradascio}, F. and {Braun}, J. and {Brinson}, B. and {Bron}, S. and {Brostean-Kaiser}, J. and {Browne}, S. and {Burgman}, A. and {Burley}, R.~T. and {Busse}, R.~S. and {Campana}, M.~A. and {Carnie-Bronca}, E.~G. and {Chen}, C. and {Chen}, Z. and {Chirkin}, D. and {Choi}, K. and {Clark}, B.~A. and {Clark}, K. and {Classen}, L. and {Coleman}, A. and {Collin}, G.~H. and {Conrad}, J.~M. and {Coppin}, P. and {Correa}, P. and {Cowen}, D.~F. and {Cross}, R. and {Dappen}, C. and {Dave}, P. and {de Clercq}, C. and {Delaunay}, J.~J. and {Delgado L{\'o}pez}, D. and {Dembinski}, H. and {Deoskar}, K. and {Desai}, A. and {Desiati}, P. and {de Vries}, K.~D. and {de Wasseige}, G. and {de With}, M. and {Deyoung}, T. and {Diaz}, A. and {D{\'\i}az-V{\'e}lez}, J.~C. and {Dittmer}, M. and {Dujmovic}, H. and {Dunkman}, M. and {Duvernois}, M.~A. and {Dvorak}, E. and {Ehrhardt}, T. and {Eller}, P. and {Engel}, R. and {Erpenbeck}, H. and {Evans}, J. and {Evenson}, P.~A. and {Fan}, K.~L. and {Fazely}, A.~R. and {Fedynitch}, A. and {Feigl}, N. and {Fiedlschuster}, S. and {Fienberg}, A.~T. and {Filimonov}, K. and {Finley}, C. and {Fischer}, L. and {Fox}, D. and {Franckowiak}, A. and {Friedman}, E. and {Fritz}, A. and {F{\"u}rst}, P. and {Gaisser}, T.~K. and {Gallagher}, J. and {Ganster}, E. and {Garcia}, A. and {Garrappa}, S. and {Gerhardt}, L. and {Ghadimi}, A. and {Glaser}, C. and {Glauch}, T. and {Gl{\"u}senkamp}, T. and {Goldschmidt}, A. and {Gonzalez}, J.~G. and {Goswami}, S. and {Grant}, D. and {Gr{\'e}goire}, T. and {Griswold}, S. and {G{\"u}nther}, C. and {Gutjahr}, P. and {Haack}, C. and {Hallgren}, A. and {Halliday}, R. and {Halve}, L. and {Halzen}, F. and {Hanson}, M. Ha Minh K. and {Hardin}, J. and {Harnisch}, A.~A. and {Haungs}, A. and {Hebecker}, D. and {Helbing}, K. and {Henningsen}, F. and {Hettinger}, E.~C. and {Hickford}, S. and {Hignight}, J. and {Hill}, C. and {Hill}, G.~C. and {Hoffman}, K.~D. and {Hoffmann}, R. and {Hokanson-Fasig}, B. and {Hoshina}, K. and {Huang}, F. and {Huber}, M. and {Huber}, T. and {Hultqvist}, K. and {H{\"u}nnefeld}, M. and {Hussain}, R. and {Hymon}, K. and {in}, S. and {Iovine}, N. and {Ishihara}, A. and {Jansson}, M. and {Japaridze}, G.~S. and {Jeong}, M. and {Jin}, M. and {Jones}, B.~J.~P. and {Kang}, D. and {Kang}, W. and {Kang}, X. and {Kappes}, A. and {Kappesser}, D. and {Kardum}, L. and {Karg}, T. and {Karl}, M. and {Karle}, A. and {Katz}, U. and {Kauer}, M. and {Kellermann}, M. and {Kelley}, J.~L. and {Kheirandish}, A. and {Kin}, K. and {Kintscher}, T. and {Kiryluk}, J. and {Klein}, S.~R. and {Koirala}, R. and {Kolanoski}, H. and {Kontrimas}, T. and {K{\"o}pke}, L. and {Kopper}, C. and {Kopper}, S. and {Koskinen}, D.~J. and {Koundal}, P. and {Kovacevich}, M. and {Kowalski}, M. and {Kozynets}, T. and {Kun}, E. and {Kurahashi}, N. and {Lad}, N. and {Lagunas Gualda}, C. and {Lanfranchi}, J.~L. and {Larson}, M.~J. and {Lauber}, F. and {Lazar}, J.~P. and {Lee}, J.~W. and {Leonard}, K. and {Leszczy{\'n}ska}, A. and {Li}, Y. and {Lincetto}, M. and {Liu}, Q.~R. and {Liubarska}, M. and {Lohfink}, E. and {Lozano Mariscal}, C.~J. and {Lu}, L. and {Lucarelli}, F. and {Ludwig}, A. and {Luszczak}, W. and {Lyu}, Y. and {Ma}, W.~Y. and {Madsen}, J. and {Mahn}, K.~B.~M. and {Makino}, Y. and {Mancina}, S. and {Mari{\c{s}}}, I.~C. and {Martinez-Soler}, I. and {Maruyama}, R. and {Mase}, K. and {McElroy}, T. and {McNally}, F. and {Mead}, J.~V. and {Meagher}, K. and {Mechbal}, S. and {Medina}, A. and {Meier}, M. and {Meighen-Berger}, S. and {Micallef}, J. and {Mockler}, D. and {Montaruli}, T. and {Moore}, R.~W. and {Morse}, R. and {Moulai}, M. and {Naab}, R. and {Nagai}, R. and {Nahnhauer}, R. and {Naumann}, U. and {Necker}, J. and {Nguyen}, L.~V. and {Niederhausen}, H. and {Nisa}, M.~U. and {Nowicki}, S.~C. and {Nygren}, D. and {Obertack}, A. and {Pollmann}, E. and {Oehler}, M. and {Oeyen}, B. and {Olivas}, A. and {O'Sullivan}, E. and {Pandya}, H. and {Pankova}, D.~V. and {Park}, N. and {Parker}, G.~K. and {Paudel}, E.~N. and {Paul}, L. and {P{\'e}rez de Los Heros}, C. and {Peters}, L. and {Peterson}, J. and {Philippen}, S. and {Pieper}, S. and {Pittermann}, M. and {Pizzuto}, A. and {Plum}, M. and {Popovych}, Y. and {Porcelli}, A. and {Prado Rodriguez}, M. and {Price}, P.~B. and {Pries}, B. and {Przybylski}, G.~T. and {Rack-Helleis}, C. Raab J. and {Raissi}, A. and {Rameez}, M. and {Rawlins}, K. and {Rea}, I.~C. and {Rehman}, A. and {Reichherzer}, P. and {Reimann}, R. and {Renzi}, G. and {Resconi}, E. and {Reusch}, S. and {Rhode}, W. and {Richman}, M. and {Riedel}, B. and {Roberts}, E.~J. and {Robertson}, S. and {Roellinghoff}, G. and {Rongen}, M. and {Rott}, C. and {Ruhe}, T. and {Ryckbosch}, D. and {Rysewyk Cantu}, D. and {Safa}, I. and {Saffer}, J. and {Sanchez Herrera}, S.~E. and {Sandrock}, A. and {Sandroos}, J. and {Santander}, M. and {Sarkar}, S. and {Sarkar}, S. and {Satalecka}, K. and {Schaufel}, M. and {Schieler}, H. and {Schindler}, S. and {Schmidt}, T. and {Schneider}, A. and {Schneider}, J. and {Schr{\"o}der}, F.~G. and {Schumacher}, L. and {Schwefer}, G. and {Sclafani}, S. and {Seckel}, D. and {Seunarine}, S. and {Sharma}, A. and {Shefali}, S. and {Silva}, M. and {Skrzypek}, B. and {Smithers}, B. and {Snihur}, R. and {Soedingrekso}, J. and {Soldin}, D. and {Spannfellner}, C. and {Spiczak}, G.~M. and {Spiering}, C. and {Stachurska}, J. and {Stamatikos}, M. and {Stanev}, T. and {Stein}, R. and {Stettner}, J. and {Steuer}, A. and {Stezelberger}, T. and {Stokstad}, R. and {St{\"u}rwald}, T. and {Stuttard}, T. and {Sullivan}, G.~W. and {Taboada}, I. and {Ter-Antonyan}, S. and {Tilav}, S. and {Tischbein}, F. and {Tollefson}, K. and {T{\"o}nnis}, C. and {Toscano}, S. and {Tosi}, D. and {Trettin}, A. and {Tselengidou}, M. and {Tung}, C.~F. and {Turcati}, A. and {Turcotte}, R. and {Turley}, C.~F. and {Twagirayezu}, J.~P. and {Ty}, B. and {Unland Elorrieta}, M.~A. and {Valtonen-Mattila}, N. and {Vandenbroucke}, J. and {van Eijndhoven}, N. and {Vannerom}, D. and {van Santen}, J. and {Verpoest}, S. and {Walck}, C. and {Watson}, T.~B. and {Weaver}, C. and {Weigel}, P. and {Weindl}, A. and {Weiss}, M.~J. and {Weldert}, J. and {Wendt}, C. and {Werthebach}, J. and {Weyrauch}, M. and {Whitehorn}, N. and {Wiebusch}, C.~H. and {Williams}, D.~R. and {Wolf}, M. and {Woschnagg}, K. and {Wrede}, G. and {Wulff}, J. and {Xu}, X.~W. and {Yanez}, J.~P. and {Yoshida}, S. and {Yu}, S. and {Yuan}, T. and {Zhangan}, Z. and {Zhelnin}, D.~P.},
  title = {{Evidence for neutrino emission from the nearby active galaxy NGC 1068}},
  journal = {Science},
  year = {2022},
  volume = {378},
  number = {6619},
  pages = {538-543},
  doi = {10.1126/science.abg3395},
  archiveprefix = {arXiv},
  eprint = {2211.09972},
  primaryclass = {astro-ph.HE},
  adsurl = {https://ui.adsabs.harvard.edu/abs/2022Sci...378..538I},
}

@book{Giunti2007fnpa.book,
  author = {{Giunti}, Carlo and {Chung}, W. Kim},
  title = {{Fundamentals of Neutrino Physics and Astrophysics}},
  year = {2007},
  adsurl = {https://ui.adsabs.harvard.edu/abs/2007fnpa.book.....G},
  publisher = {Oxford University Press},
}

@article{IceCube2026PRL_flavour,
  title = {Characterization of the Three-Flavor Composition of Cosmic Neutrinos with IceCube},
  author = {Abbasi, R. and Ackermann, M. and Adams, J. and Agarwalla, S. K. and Aguilar, J. A. and Ahlers, M. and Alameddine, J. M. and Ali, S. and Amin, N. M. and Andeen, K. and Arg\"uelles, C. and Ashida, Y. and Athanasiadou, S. and Axani, S. N. and Babu, R. and Bai, X. and Baines-Holmes, J. and Balagopal V., A. and Barwick, S. W. and Bash, S. and Basu, V. and Bay, R. and Beatty, J. J. and Becker Tjus, J. and Behrens, P. and Beise, J. and Bellenghi, C. and Benkel, B. and BenZvi, S. and Berley, D. and Bernardini, E. and Besson, D. Z. and Blaufuss, E. and Bloom, L. and Blot, S. and Bodo, I. and Bontempo, F. and Book Motzkin, J. Y. and Boscolo Meneguolo, C. and B\"oser, S. and Botner, O. and B\"ottcher, J. and Braun, J. and Brinson, B. and Brisson-Tsavoussis, Z. and Burley, R. T. and Butterfield, D. and Campana, M. A. and Carloni, K. and Carpio, J. and Chattopadhyay, S. and Chau, N. and Chen, Z. and Chirkin, D. and Choi, S. and Clark, B. A. and Coleman, A. and Coleman, P. and Collin, G. H. and Coloma Borja, D. A. and Connolly, A. and Conrad, J. M. and Cowen, D. F. and De Clercq, C. and DeLaunay, J. J. and Delgado, D. and Delmeulle, T. and Deng, S. and Desiati, P. and de Vries, K. D. and de Wasseige, G. and DeYoung, T. and D\'{\i}az-V\'elez, J. C. and DiKerby, S. and Ding, T. and Dittmer, M. and Domi, A. and Draper, L. and Dueser, L. and Durnford, D. and Dutta, K. and DuVernois, M. A. and Ehrhardt, T. and Eidenschink, L. and Eimer, A. and Eller, P. and Ellinger, E. and Els\"asser, D. and Engel, R. and Erpenbeck, H. and Esmail, W. and Eulig, S. and Evans, J. and Evenson, P. A. and Fan, K. L. and Fang, K. and Farrag, K. and Fazely, A. R. and Fedynitch, A. and Feigl, N. and Finley, C. and Fischer, L. and Fox, D. and Franckowiak, A. and Fukami, S. and F\"urst, P. and Gallagher, J. and Ganster, E. and Garcia, A. and Garcia, M. and Garg, G. and Genton, E. and Gerhardt, L. and Ghadimi, A. and Gl\"usenkamp, T. and Gonzalez, J. G. and Goswami, S. and Granados, A. and Grant, D. and Gray, S. J. and Griffin, S. and Griswold, S. and Groth, K. M. and Guevel, D. and G\"unther, C. and Gutjahr, P. and Ha, C. and Haack, C. and Hallgren, A. and Halve, L. and Halzen, F. and Hamacher, L. and Ha Minh, M. and Handt, M. and Hanson, K. and Hardin, J. and Harnisch, A. A. and Hatch, P. and Haungs, A. and H\"au\ss{}ler, J. and Helbing, K. and Hellrung, J. and Henke, B. and Hennig, L. and Henningsen, F. and Heuermann, L. and Hewett, R. and Heyer, N. and Hickford, S. and Hidvegi, A. and Hill, C. and Hill, G. C. and Hmaid, R. and Hoffman, K. D. and Hooper, D. and Hori, S. and Hoshina, K. and Hostert, M. and Hou, W. and Hrywniak, M. and Huber, T. and Hultqvist, K. and Hymon, K. and Ishihara, A. and Iwakiri, W. and Jacquart, M. and Jain, S. and Janik, O. and Jansson, M. and Jeong, M. and Jin, M. and Kamp, N. and Kang, D. and Kang, W. and Kappes, A. and Kardum, L. and Karg, T. and Karl, M. and Karle, A. and Katil, A. and Kauer, M. and Kelley, J. L. and Khanal, M. and Khatee Zathul, A. and Kheirandish, A. and Kimku, H. and Kiryluk, J. and Klein, C. and Klein, S. R. and Kobayashi, Y. and Kochocki, A. and Koirala, R. and Kolanoski, H. and Kontrimas, T. and K\"opke, L. and Kopper, C. and Koskinen, D. J. and Koundal, P. and Kowalski, M. and Kozynets, T. and Kravka, A. and Krieger, N. and Krishnamoorthi, J. and Krishnan, T. and Kruiswijk, K. and Krupczak, E. and Kumar, A. and Kun, E. and Kurahashi, N. and Lad, N. and Lagunas Gualda, C. and Lallement Arnaud, L. and Lamoureux, M. and Larson, M. J. and Lauber, F. and Lazar, J. P. and Leonard DeHolton, K. and Leszczy\ifmmode \acute{n}\else \'{n}\fi{}ska, A. and Liao, J. and Lin, C. and Liu, Q. R. and Liu, Y. T. and Liubarska, M. and Love, C. and Lu, L. and Lucarelli, F. and Luszczak, W. and Lyu, Y. and Macdonald, M. and Madsen, J. and Magnus, E. and Makino, Y. and Manao, E. and Mancina, S. and Mand, A. and Mari\ifmmode \mbox{\c{s}}\else \c{s}\fi{}, I. C. and Marka, S. and Marka, Z. and Marten, L. and Martinez-Soler, I. and Maruyama, R. and Mauro, J. and Mayhew, F. and McNally, F. and Mead, J. V. and Meagher, K. and Mechbal, S. and Medina, A. and Meier, M. and Merckx, Y. and Merten, L. and Mitchell, J. and Molchany, L. and Mondal, S. and Montaruli, T. and Moore, R. W. and Morii, Y. and Mosbrugger, A. and Moulai, M. and Mousadi, D. and Moyaux, E. and Mukherjee, T. and Naab, R. and Nakos, M. and Naumann, U. and Necker, J. and Neste, L. and Neumann, M. and Niederhausen, H. and Nisa, M. U. and Noda, K. and Noell, A. and Novikov, A. and Obertacke, A. and O'Dell, V. and Olivas, A. and Orsoe, R. and Osborn, J. and O'Sullivan, E. and Palusova, V. and Pandya, H. and Parenti, A. and Park, N. and Parrish, V. and Paudel, E. N. and Paul, L. and P\'erez de los Heros, C. and Pernice, T. and Petersen, T. C. and Peterson, J. and Plum, M. and Pont\'en, A. and Poojyam, V. and Popovych, Y. and Prado Rodriguez, M. and Pries, B. and Procter-Murphy, R. and Przybylski, G. T. and Pyras, L. and Raab, C. and Rack-Helleis, J. and Rad, N. and Ravn, M. and Rawlins, K. and Rechav, Z. and Rehman, A. and Reistroffer, I. and Resconi, E. and Reusch, S. and Rho, C. D. and Rhode, W. and Ricca, L. and Riedel, B. and Rifaie, A. and Roberts, E. J. and Rongen, M. and Rosted, A. and Rott, C. and Ruhe, T. and Ruohan, L. and Ryckbosch, D. and Saffer, J. and Salazar-Gallegos, D. and Sampathkumar, P. and Sandrock, A. and Sanger-Johnson, G. and Santander, M. and Sarkar, S. and Scarnera, M. and Schaile, P. and Schaufel, M. and Schieler, H. and Schindler, S. and Schlickmann, L. and Schl\"uter, B. and Schl\"uter, F. and Schmeisser, N. and Schmidt, T. and Schr\"oder, F. G. and Schumacher, L. and Schwirn, S. and Sclafani, S. and Seckel, D. and Seen, L. and Seikh, M. and Seunarine, S. and Sevle Myhr, P. A. and Shah, R. and Shah, S. and Shefali, S. and Shimizu, N. and Skrzypek, B. and Snihur, R. and Soedingrekso, J. and S\o{}gaard, A. and Soldin, D. and Soldin, P. and Sommani, G. and Spannfellner, C. and Spiczak, G. M. and Spiering, C. and Stachurska, J. and Stamatikos, M. and Stanev, T. and Stezelberger, T. and St\"urwald, T. and Stuttard, T. and Sullivan, G. W. and Taboada, I. and Ter-Antonyan, S. and Terliuk, A. and Thakuri, A. and Thiesmeyer, M. and Thompson, W. G. and Thwaites, J. and Tilav, S. and Tollefson, K. and Toscano, S. and Tosi, D. and Trettin, A. and Upadhyay, A. K. and Upshaw, K. and Vaidyanathan, A. and Valtonen-Mattila, N. and Valverde, J. and Vandenbroucke, J. and Van Eeden, T. and van Eijndhoven, N. and Van Rootselaar, L. and van Santen, J. and Vara, J. and Varsi, F. and Venugopal, M. and Vereecken, M. and Vergara Carrasco, S. and Verpoest, S. and Veske, D. and Vijai, A. and Villarreal, J. and Walck, C. and Wang, A. and Warrick, E. H. S. and Weaver, C. and Weigel, P. and Weindl, A. and Weldert, J. and Wen, A. Y. and Wendt, C. and Werthebach, J. and Weyrauch, M. and Whitehorn, N. and Wiebusch, C. H. and Williams, D. R. and Witthaus, L. and Wolf, M. and Wrede, G. and Xu, X. W. and Yanez, J. P. and Yao, Y. and Yildizci, E. and Yoshida, S. and Young, R. and Yu, F. and Yu, S. and Yuan, T. and Yun-C\'arcamo, S. and Zander Jurowitzki, A. and Zegarelli, A. and Zhang, S. and Zhang, Z. and Zhelnin, P. and Zilberman, P.},
  collaboration = {IceCube Collaboration},
  journal = {Phys. Rev. Lett.},
  volume = {137},
  issue = {8},
  pages = {081002},
  numpages = {9},
  year = {2026},
  publisher = {American Physical Society},
  doi = {10.1103/vntd-m133},
  url = {https://link.aps.org/doi/10.1103/vntd-m133}
}

@article{SNO2025PRL,
  title = {Measurement of Reactor Antineutrino Oscillation at $\mathrm{SNO}+$},
  author = {Abreu, M. and Albanese, V. and Allega, A. and Alves, R. and Anderson, M. R. and Andringa, S. and Anselmo, L. and Antunes, J. and Arushanova, E. and Asahi, S. and Askins, M. and Asner, D. M. and Auty, D. J. and Back, A. R. and Back, S. and Bacon, A. and Baltazar, T. and Bar\~ao, F. and Barnard, Z. and Barr, A. and Barros, N. and Bartlett, D. and Bayes, R. and Beaudoin, C. and Beier, E. W. and Berardi, G. and Bezerra, T. S. and Bialek, A. and Biller, S. D. and Blucher, E. and Boeltzig, A. and Bonventre, R. and Boulay, M. and Braid, D. and Caden, E. and Callaghan, E. J. and Caravaca, J. and Carvalho, J. and Cavalli, L. and Chauhan, D. and Chen, M. and Cheng, S. and Chkvorets, O. and Clark, K. J. and Cleveland, B. and Connors, C. and Cookman, D. and Corning, J. and Coulter, I. T. and Cox, M. A. and Cressy, D. and Dai, X. and Darrach, C. and DeGraw, S. and Dehghani, R. and Deloye, J. and Depatie, M. M. and Descamps, F. and Dima, C. and Dittmer, J. and Dixon, K. H. and Di Lodovico, F. and Doxtator, A. and Duhaime, N. and Duncan, F. and Dunger, J. and Earle, A. D. and Esmaeilian, M. S. and Fabris, D. and Falk, E. and Farrugia, A. and Fatemighomi, N. and Felber, C. and Fischer, V. and Fletcher, E. and Ford, R. and Frankiewicz, K. and Gagnon, N. and Gaur, A. and Gauthier, J. and Gibson-Foster, A. and Gilje, K. and Gonz\'alez-Reina, O. I. and Gooding, D. and Gorel, P. and Graham, K. and Grant, C. and Grove, J. and Grullon, S. and Guillian, E. and Hahn, R. L. and Hall, S. and Hallin, A. L. and Hallman, D. and Hans, S. and Hartnell, J. and Harvey, P. and Hearns, C. and Hebert, M. R. and Hedayatipour, M. and Heintzelman, W. J. and Heise, J. and Helmer, R. L. and Hewitt, C. and Hodak, B. and Hodak, M. and Hood, M. and Horne, D. and Howe, M. and Hreljac, B. and Hu, J. and Huang, P. and Hunt-Stokes, R. and Iida, T. and In\'acio, A. S. and Jackson, C. M. and Jelley, N. A. and Jillings, C. J. and Jones, C. and Jones, P. G. and Kaluzienski, S. and Kamdin, K. and Kaptanoglu, T. and Kaspar, J. and Keeter, K. and Kefelian, C. and Khaghani, P. and Kippenbrock, L. and Kladnik, J. and Klein, J. R. and Knapik, R. and Kofron, J. and Kormos, L. L. and Korte, S. and Krar, B. and Kraus, C. and Krauss, C. B. and Kroupov\'a, T. and Labe, K. and Lafleur, F. and Lake, C. and Lam, I. and Lan, C. and Land, B. J. and Lane, R. and Langrock, S. and Larochelle, P. and Larose, S. and LaTorre, A. and Lawson, I. and Lebanowski, L. and Lee, J. and Lefebvre, C. and Lefeuvre, G. M. and Leming, E. J. and Li, A. and Li, O. and Lidgard, J. and Liggins, B. and Liimatainen, P. and Lin, Y. H. and Liu, X. and Liu, Y. and Lozza, V. and Luo, M. and Maguire, S. and Maio, A. and Majumdar, K. and Manecki, S. and Maneira, J. and Martin, R. D. and Marzec, E. and Mastbaum, A. and Mathewson, A. and McCauley, N. and McDonald, A. B. and McFarlane, K. and Mekarski, P. and Meyer, M. and Miller, C. and Mills, C. and Milton, G. and Mlejnek, M. and Mony, E. and Morissette, B. and Morris, D. and Morton-Blake, I. and Mottram, M. J. and Mubasher, M. and Nae, S. and Naugle, S. and Newcomer, M. and Nirkko, M. and Nolan, L. J. and Novikov, V. M. and O'Keeffe, H. M. and O'Sullivan, E. and Orebi Gann, G. D. and Ouyang, S. and Page, J. and Pal, S. and Paleshi, K. and Parker, W. and Parnell, M. J. and Paton, J. and Peeters, S. J. M. and Pershing, T. and Petriw, Z. and Petzoldt, J. and Pickard, L. J. and Pracsovics, D. and Prior, G. and Prouty, J. C. and Quenallata, B. and Quirk, S. and Ravi, P. and Read, S. and Reichold, A. and Reinhard, M. and Riccetto, S. and Rigan, M. and Ritchie, I. and Robertson, A. and Robertson, B. C. and Rose, J. and Rosero, R. and Rost, P. M. and Rumleskie, J. and S\"orensen, A. and Schrock, P. and Schumaker, M. A. and Schwendener, M. H. and Scislowski, D. and Secrest, J. and Seddighin, M. and Segui, L. and Seibert, S. and Semenec, I. and Shaker, F. and Shantz, T. and Sharma, M. K. and Shen, J. and Shokair, T. M. and Sibley, L. and Simms, J. and Sinclair, J. R. and Singh, K. and Skensved, P. and Smiley, M. and Sonley, T. and St-Amant, M. and Stainforth, R. and Stankiewicz, S. and Strait, M. and Stringer, M. I. and Stripay, A. and Svoboda, R. and Tacchino, S. and Tafirout, R. and Tam, B. and Tanguay, C. and Tatar, J. and Tian, L. and Tolich, N. and Tseng, J. and Tseung, H. W. C. and Turner, E. and V\'azquez-J\'auregui, E. and Valder, S. and Van Berg, R. and Veinot, J. G. C. and Virtue, C. J. and von Krosigk, B. and Walker, J. M. G. and Walker, M. and Wallig, J. and Walton, S. C. and Wang, F. and Wang, J. and Ward, M. and Waterfield, J. and Weigand, J. J. and White, R. F. and Wilkerson, J. F. and Wilson, J. R. and Wilson, J. D. and Winchester, T. J. and Woosaree, P. and Wright, A. and Yang, S. and Yazigi, K. and Ye, Z. and Yeh, M. and Yu, S. and Zhang, T. and Zhang, Y. and Zhao, T. and Zuber, K. and Zummo, A.},
  collaboration = {$\mathrm{SNO}+\text{Collaboration}$},
  journal = {Phys. Rev. Lett.},
  volume = {135},
  issue = {12},
  pages = {121801},
  numpages = {8},
  year = {2025},
  publisher = {American Physical Society},
  doi = {10.1103/gypt-lc9v},
  url = {https://link.aps.org/doi/10.1103/gypt-lc9v}
}

@article{Borexino2020PRD,
  title = {Improved measurement of $^{8}\mathrm{B}$ solar neutrinos with $1.5\text{ }\text{ }\mathrm{kt}\ifmmode\cdot\else\textperiodcentered\fi{}\mathrm{y}$ of Borexino exposure},
  author = {Agostini, M. and Altenm\"uller, K. and Appel, S. and Atroshchenko, V. and Bagdasarian, Z. and Basilico, D. and Bellini, G. and Benziger, J. and Bick, D. and Bravo, D. and Caccianiga, B. and Calaprice, F. and Caminata, A. and Cavalcante, P. and Chepurnov, A. and D'Angelo, D. and Davini, S. and Derbin, A. and Di Giacinto, A. and Di Marcello, V. and Ding, X. F. and Di Ludovico, A. and Di Noto, L. and Drachnev, I. and Formozov, A. and Franco, D. and Galbiati, C. and Gschwender, M. and Ghiano, C. and Giammarchi, M. and Goretti, A. and Gromov, M. and Guffanti, D. and Hagner, C. and Houdy, T. and Hungerford, E. and Ianni, Aldo and Ianni, Andrea and Jany, A. and Jeschke, D. and Kobychev, V. and Korga, G. and Kumaran, S. and Lachenmaier, T. and Laubenstein, M. and Litvinovich, E. and Lombardi, P. and Lomskaya, I. and Ludhova, L. and Lukyanchenko, G. and Lukyanchenko, L. and Machulin, I. and Marcocci, S. and Martyn, J. and Meroni, E. and Meyer, M. and Miramonti, L. and Misiaszek, M. and Muratova, V. and Neumair, B. and Nieslony, M. and Nugmanov, R. and Oberauer, L. and Orekhov, V. and Ortica, F. and Pallavicini, M. and Papp, L. and Penek, \"O. and Pietrofaccia, L. and Pilipenko, N. and Pocar, A. and Raikov, G. and Ranalli, M. T. and Ranucci, G. and Razeto, A. and Re, A. and Redchuk, M. and Romani, A. and Rossi, N. and Rottenanger, S. and Sch\"onert, S. and Semenov, D. and Skorokhvatov, M. and Smirnov, O. and Sotnikov, A. and Suvorov, Y. and Tartaglia, R. and Testera, G. and Thurn, J. and Unzhakov, E. and Vishneva, A. and Vogelaar, R. B. and von Feilitzsch, F. and Wojcik, M. and Wurm, M. and Zavatarelli, S. and Zuber, K. and Zuzel, G.},
  collaboration = {Borexino Collaboration},
  journal = {Phys. Rev. D},
  volume = {101},
  issue = {6},
  pages = {062001},
  numpages = {14},
  year = {2020},
  publisher = {American Physical Society},
  doi = {10.1103/PhysRevD.101.062001},
  url = {https://link.aps.org/doi/10.1103/PhysRevD.101.062001}
}

@book{Barger13Book,
  author = {{Barger}, Vernon and {Marfatia}, Danny and {Whisnant}, Kerry},
  publisher = {Princeton University Press},
  title = {{The Physics of Neutrinos}},
  year = {2013},
  adsurl = {https://ui.adsabs.harvard.edu/abs/2013phne.book.....B},
}

\PublishersNote{}
\end{adjustwidth}
\end{document}